\documentclass[a4paper,USenglish]{article}
\usepackage[T1]{fontenc}

\usepackage{amsmath}
\usepackage{amssymb}
\usepackage{mathtools}
\usepackage{booktabs}
\usepackage{tikz}
\usetikzlibrary{positioning, calc, arrows.meta, decorations.pathreplacing, fit, backgrounds}

\usepackage{amsthm}
\usepackage{authblk}
\usepackage{fancyhdr}
\usepackage{etoolbox}
\usepackage{hyperref}
\usepackage[
a4paper,
margin=1in
]{geometry}
\newtheorem{theorem}{Theorem}[section]
\newtheorem{lemma}[theorem]{Lemma}
\newtheorem{proposition}[theorem]{Proposition}

\theoremstyle{definition}

\theoremstyle{remark}

\newcommand{\OPT}{\operatorname{OPT}}
\newcommand{\OPTp}{\operatorname{OPT}'}
\newcommand{\len}{\operatorname{len}}
\newcommand{\Vis}{\operatorname{Vis}}
\newcommand{\dur}{\operatorname{dur}}
\newcommand{\occ}{\operatorname{occ}}
\newcommand{\poly}{\operatorname{poly}}

\title{Weighted Multi-Robot Patrolling:
	Constant-Factor Approximations on Trees}

\author[1]{Soroush Sahraei}
\author[2]{Li-Hsuan Chen}
\author[1]{Shang-En Huang}
\author[3]{Hao-Tsung Yang}

\affil[1]{National Taiwan University, Taiwan}
\affil[2]{National Chung Cheng University, Taiwan}
\affil[3]{National Central University, Taiwan}

\fancypagestyle{plain}{
	\fancyhf{}
	\fancyfoot[C]{\thepage}
	
}

\date{}

\begin{document}

\maketitle

\begin{abstract}
We consider the weighted min-max latency multi-robot patrolling problem.
Given $n$ sites, each with a weight $w_v > 0$, and $k$ robots, a patrolling
schedule specifies the trajectory of each robot over an infinite time horizon.
The latency $L_v$ of a site $v$ is the supremum of the lengths of time
intervals during which no robot visits $v$, and the objective is to minimize
the maximum weighted latency $\max_v w_v L_v$.

For tree metrics, we give a polynomial-time $(2k^2+5k+1)$-approximation
and, for every $\varepsilon\in(0,1]$, a $(28k-12+\varepsilon)$-approximation
with running time polynomial in the input length and $1/\varepsilon$.
To our knowledge, these are the first approximation algorithms for weighted
tree instances whose approximation factors depend only on $k$ and not on the
aspect ratio $\rho = w_{\max}/w_{\min}$.
Compared with the $O(k(1+\log\rho))$ guarantees of Chen, Hung, and Klasing~(AAIM 2024),
the second bound removes the dependence on $\rho$ while keeping a linear
dependence on $k$; in particular, both bounds yield a constant-factor
approximation on trees for every fixed number of robots.

We give two complementary results. First, we prove that weighted patrolling
on trees is strongly NP-hard for every fixed $k \ge 1$, even when all weights
and edge lengths are polynomially bounded. Second, on a path, for fixed $k$
and $\varepsilon \in (0,1]$, we obtain a $(4+\varepsilon)$-approximation with
running time polynomial in the number of sites, the aspect ratio,
$1/\varepsilon$, and the input bit length, improving the previous factor
of $12$ for weighted one-dimensional instances from~(WAFR 2021).
\end{abstract}

\section{Introduction}
\label{sec:introduction}
Persistent monitoring requires a team of robots to revisit important
locations throughout an infinite time horizon, as in robotic
surveillance~\cite{leahy2016surveillance}, ocean
sampling~\cite{smith2011ocean}, and infrastructure
inspection~\cite{alamdari2014}, since information obtained from earlier
observations becomes outdated~\cite{smith2012persistent,cassandras2013monitoring}.
The central question is how to coordinate repeated visits so that no
location remains unattended for too long, as in cooperative patrolling
and persistent monitoring in graph
environments~\cite{pasqualetti2012cooperative,alamdari2014}. Different
applications emphasize worst-case idleness, expected return times, or
protection against strategic attackers~\cite{basilico2022}. We study
the worst-case interval between visits, with site-specific priorities
and identical robots.

Let $L_v$ denote the longest visit-free interval at a site $v$, and let
$w_v>0$ represent its importance; the objective is to minimize
$\max_v w_v L_v$, so a site with twice the weight must be revisited
within half the time for the same cost. Equivalently, a schedule has
cost at most $C$ exactly when every site $v$ has latency at most
$C/w_v$, connecting weighted latency minimization to patrolling with
individual waiting-time constraints. This is the \emph{min-max latency
multi-robot patrolling problem}. Weighted refresh times also appear in cooperative patrolling via
weighted tours~\cite{pasqualetti2012weighted}, while the single-robot
weighted latency objective was studied by Alamdari, Fata, and
Smith~\cite{alamdari2014}.

\textbf{The tree setting.} Our $n$ sites lie on a finite tree $T$ with
positive edge lengths and are patrolled by $k$ identical unit-speed
robots that may wait. $\OPT_k$ (or $\OPT$) denotes the infimum of the
maximum weighted latency over all schedules, and
$\rho:=w_{\max}/w_{\min}$ is the aspect ratio of the weights;
Section~\ref{sec:prelim} gives the precise model. Deleting an edge splits a tree into two
parts that robots can connect only through that edge, which lets us
account jointly for the travel of sites with different revisit periods.
On a path, the sites are also linearly ordered, which our search
exploits. Earlier work on cooperative patrolling distinguishes chain,
tree, and general graph roadmaps~\cite{pasqualetti2012cooperative};
patrolling every point of a geometric tree has also been studied by
Czyzowicz, Kosowski, Kranakis, and Taleb~\cite{czyzowicz2017trees}. Our
setting instead has finitely many sites with arbitrary positive
weights.

\subsection{Related Work}
In general metrics, the unweighted single-robot problem contains the
traveling-salesman problem~\cite{afshani2021}. On a tree, however, that
case is easy: the corresponding tour traverses each edge of the minimal
subtree spanning the sites twice. Unequal weights create a different
difficulty, since a schedule must combine visits on widely separated
time scales. With several robots, a partition of the sites into
independent routes may also be suboptimal, because sites may be served
cooperatively.

The deadline interpretation also connects our problem to periodic latency
and resource minimization. Coene, Spieksma, and
Woeginger~\cite{coene2011} study periodic latency problems, including
minimizing the number of servers needed to satisfy client-specific
revisit bounds. Their model assigns clients to individual servers,
whereas our robots may share the service of a site.
Asghar, Smith, and Sundaram~\cite{asghar2019} study
the corresponding multi-robot resource-minimization problem and give an
$O(1+\log\rho)$ approximation, where their $\rho$ is the ratio of
the largest to the smallest latency requirement.
Here the number of robots is fixed by the instance, and we minimize the
common scaling of all revisit bounds.

For a single robot, Alamdari, Fata, and Smith~\cite{alamdari2014} give
$O(\log n)$- and $O(1+\log\rho)$-approximation algorithms; bamboo
garden trimming~\cite{gasieniec2024} is a related recurring-service
model. For $k$ robots in general metrics, the authors
of~\cite{afshani2021} obtain an $O(k^2(1+\log\rho))$-approximation, and
Chen, Hung, and Klasing~\cite{chk2024} improve this to
$O(k(1+\log\rho))$ with multiclass minimum spanning forests, building on
min-max tree covers~\cite{even2004,khani2014}. Writing
$h:=\lfloor\log_2\rho\rfloor+1$, their single-robot bound is $5h$; for
$k\ge2$, their analysis gives $22kh$, with a $9kh$ variant using a more
expensive tree-cover subroutine. Both analyses handle the weight
classes separately: the lower bound certifies only the costliest
class, while the schedule pays for all of them. Hence their factors depend
on $\rho$ even for fixed $k$. For uniform weights, the authors
of~\cite{afshani2022} show that an optimal cyclic schedule is within a
factor $2(1-1/k)$ of optimal, which yields a
$(3(1-1/k)+\varepsilon)$-approximation in general metrics for fixed
$k\ge2$; unequal weights require a different treatment of revisit
periods.

The line has received particular attention. For two robots, there is a
$\sqrt3$-approximation with nonuniform visitation
requirements~\cite{chuangpishit2018} and a PTAS for individual waiting
times~\cite{damaschke2020}; exact discrete instances admit a
configuration-graph formulation~\cite{damaschke2021}. For any fixed
number of robots, the authors of~\cite{afshani2021} give a
$12$-approximation in $(n\rho)^{O(k)}$ time; we improve this to
$4+\varepsilon$.

Replenishment with fixed turnover times has a similar deadline structure. The authors of~\cite{bosman2022} require each client to be visited within
its prescribed number of days and obtain, on trees, a $2$
approximation for the average daily-tour cost and a $6$ approximation
for the maximum, with a discrete-day depot model that differs from
continuous latency minimization. Their rounding of periods to powers
of two and edge-based accounting nonetheless give useful tools for
coordinating recurring visits; our tree algorithm adapts these ideas
and relates the resulting edge load directly to an unrestricted
continuous patrol schedule.

\subsection{Our Results}
We establish approximation guarantees for weighted patrolling on trees
and paths, together with a strong NP-hardness result on trees. The central
question for the tree case is whether the approximation factor can be
made independent of $\rho$ while retaining polynomial running time.
The difficulty is that previous methods certify the optimum one weight
class at a time, so they cannot account for travel shared between
classes. What is needed is a lower bound that charges this shared travel
once, and on a tree the structure provides one.

\begin{theorem}[Trees]\label{tree:thm:main}
Let $k\ge1$ be an integer.  Weighted min-max latency patrolling on a finite
tree has (i) a polynomial-time $(2k^2+5k+1)$-approximation, and
(ii) for every rational $\varepsilon\in(0,1]$, a deterministic
$(28k-12+\varepsilon)$-approximation whose running time and output size
are polynomial in the input bit length and $1/\varepsilon$.  In (i) the schedule is represented by residue classes. In (ii) each robot
repeats an explicitly listed finite sequence of depot tours and waits.
\end{theorem}

Using part~(i) exactly when $k\le10$ achieves
$\min\{2k^2+5k+1,\ 28k-12+\varepsilon\}$. For $k=1,2,3$, the factors in
(i) are $8$, $19$, and $34$, respectively. For every fixed $k$ the
factor is thus constant regardless of $\rho$; we do not claim to beat
the general-metric bounds for every $k$ and $\rho$.

\textbf{Techniques.} Part~(i) has three components. First, it greedily clusters the sites around at most
$k$ depots~\cite{afshani2021} and gives each cluster one robot. Second, the
robot repeats frames: a fixed tour of the heavy sites, followed by one
of a family of tours that visit lighter sites with power-of-two
periods~\cite{bosman2022}. The frame length is controlled by one
\emph{edge load} $\Phi=2\sum_e\ell_e/p_e$, where $p_e$ is the shortest
period below edge $e$, so every edge is paid for once for all weight
classes. Finally, the key step charges $\Phi$ to any near-optimal schedule. We
cut time into slabs of length $3\OPT/\bar w$, where $\bar w$ is the depot
weight, and close the travel inside the cluster during each slab into a
curve through the depot. These curves must cross every edge $e$ twice
in every $p_e$ consecutive slabs. Since the depot is revisited at least
every $\OPT/\bar w$ time units, some robot is always near it, on average
within $\OPT/(4\bar w)$, so one connection per slab is cheap. The
other $k-1$ connections cost up to the cluster radius $O(k\OPT/\bar w)$,
which gives the factor $2k^2+5k+1$.

Part~(ii) removes this quadratic term. Under a schedule of cost $C$,
the ball of radius $C/(2\bar w)$ around a depot always contains a robot.
Contracting the ball to a point therefore lets us drop one robot while
keeping every visit outside the ball. After one contraction per depot,
the paths connecting a slab to its depot span a subtree with at most
$k+1$ leaves. Its length is $O(kC/\bar w)$, because the contracted balls
charged to the same branch point have more than doubling radii.

The linear order of sites on a path yields a stronger approximation.

\begin{theorem}[Paths]\label{path:thm:main}
Fix a constant integer $k\ge1$ and $\varepsilon\in(0,1]$.
Given $n$ weighted sites on a path, there is an algorithm that outputs
a continuous schedule with $\max_{v}w_vL_v\le(4+\varepsilon)\OPT$ in
time $n^{7k}\rho^{3k+1}\varepsilon^{-3k}
\cdot\poly(\text{input bit length},\log(1/\varepsilon))$, which is
polynomial in $n$, the numerical value of $\rho$, $1/\varepsilon$, and
the input bit length.
\end{theorem}

The bound is polynomial in the value of $\rho$, not in its bit length.
The authors of~\cite{afshani2021} reduce the problem to hierarchical
time-window feasibility and search only standard schedules assembled
from atomic schedules; this restriction costs a factor of $3$, for an
overall factor of $12$. We keep only the two factors of $2$, from weight
rounding and from converting window feasibility to latency, plus an
arbitrarily small discretization loss, by searching exact canonical
descriptions of window-feasible schedules with a grid dynamic program.

Finally, the absence of cycles in the metric does not make exact
weighted optimization easy. The decision problem asks whether a given
instance admits a $k$-robot schedule of cost at most a rational
threshold $C$.

\begin{theorem}[Hardness on trees]\label{thm:hardness}
For every fixed integer $k\ge1$, the decision version of weighted
min-max latency patrolling on trees is NP-hard, even when all edge
lengths and weights are rationals whose numerators and denominators
are bounded by a polynomial in $n$. In particular, the problem is
strongly NP-hard.
\end{theorem}

The reduction encodes \emph{Dense Pinwheel
Scheduling}~\cite{holte1989}, shown NP-hard by Kleinberg and
Mishra~\cite{kleinberg2026} and strongly NP-hard by Kobayashi, Lin, and
Swernofsky~\cite{kobayashi2026}, as one robot on a weighted
star (Section~\ref{sec:hardness}). Even a single robot is thus hard on a
tree once weights differ, and unless $\mathrm{P}=\mathrm{NP}$ no exact
algorithm on trees runs in time polynomial in $n$ and $\rho$, unlike
the approximation for paths in Theorem~\ref{path:thm:main}.

Sections~\ref{sec:tree} and~\ref{sec:linear} prove the two tree bounds. Section~\ref{sec:hardness} gives the reduction, and Section~\ref{sec:path-overview} develops the path algorithm.

\section{Preliminaries}
\label{sec:prelim}
\subsection{Schedules and visit times}

\textbf{Instances and distances.} Fix an integer $k\ge1$. An instance consists of a finite tree
$T=(V_T,E)$ with positive rational edge lengths $\ell_e$, a nonempty
finite set of sites $\mathcal V$ on $T$, and a positive rational weight $w_v$
for each $v\in\mathcal V$. Edge lengths and weights are encoded in
binary. We regard $T$ as a metric space, including the interiors of its
edges, with shortest-path distance $d$. By subdividing edges, we may
assume $\mathcal V\subseteq V_T$; coincident sites can be merged,
keeping the largest weight. Vertices outside $\mathcal V$ impose no
visitation requirement. Write $n:=|\mathcal V|$,
$w_{\min}:=\min_{v\in\mathcal V}w_v$, $w_{\max}:=\max_{v\in\mathcal V}w_v$,
and $\rho:=w_{\max}/w_{\min}$.
When $n\ge2$, let $d_{\min}:=\min\{d(u,v):u,v\in\mathcal V,\ u\ne v\}$.

\textbf{Schedules and latency.} A $k$-robot schedule is a collection of trajectories
$f_1,\ldots,f_k:[0,\infty)\to T$ satisfying
$d(f_r(t),f_r(t'))\le|t-t'|$ for all $r\in\{1,\ldots,k\}$, $t,t'\ge0$.
Thus robots have speed at most one, may wait or reverse direction, and
may start anywhere in $T$. A site is visited whenever any robot is at
its location, including when a robot merely passes through it.
For each site $v$, let $\Vis(v):=\{t\ge0:f_r(t)=v\text{ for some }r\}$.
This set is closed because the trajectories are continuous. Define the
latency by $L_v:=\sup\{t_2-t_1:0\le t_1<t_2,\ [t_1,t_2]\cap\Vis(v)=\varnothing\}$,
with the supremum of the empty set taken to be zero. This definition
includes the time before the first visit; a site that is eventually
abandoned has infinite latency. The cost and optimal value are
$\operatorname{cost}(f):=\max_{v\in\mathcal V}w_vL_v$ and
$\OPT_k:=\inf_f\operatorname{cost}(f)$.
We write $\OPT$ when $k$ is understood. The infimum ranges over all
continuous schedules, not only periodic ones or ones that assign each
site to a fixed robot, and need not be attained.
The definitions of $\Vis(x)$ and $L_x$ apply verbatim to every point
$x\in T$, and to schedules on any finite metric tree in place of $T$.

\begin{lemma}[Latency-window criterion]\label{prelim:lem:window}
For every site $v$ and $p>0$, we have $L_v\le p$ if and only if every
closed interval $[t,t+p]$, $t\ge0$, contains a visit to $v$.
\end{lemma}

\begin{proof}
If a closed interval of length $p$ contains no visit, closedness of
$\Vis(v)$ allows that interval to be extended slightly to the right
without encountering a visit. This gives a visit-free interval longer
than $p$. Conversely, a visit-free interval longer than $p$ contains
a closed visit-free subinterval of length $p$.
\end{proof}

Consequently, for $C>0$, a schedule has cost at most $C$ precisely when
every site $v$ is visited in every closed interval of length $C/w_v$.
If $n\le k$, placing one stationary robot at each site yields
$\OPT_k=0$.

\textbf{Restarting and a lower bound.} For $t_0\ge0$, the shifted schedule $t\mapsto f(t_0+t)$ has latency at
most $L_x$ at every point $x$, since its visit-free intervals are shifted
visit-free intervals of $f$. If $L_x<\infty$, then $x$ is visited at
arbitrarily late times, so we may restart a schedule at a visit to $x$
and assume $0\in\Vis(x)$. If $n\ge k+1$, then $\OPT_k\ge w_{\min}d_{\min}$. Indeed, suppose a schedule has cost $c<w_{\min}d_{\min}$, and
choose $\lambda$ with $c/w_{\min}<\lambda<d_{\min}$.  Every site has
$L_v\le c/w_v<\lambda$, so by Lemma~\ref{prelim:lem:window} the interval
$[0,\lambda]$ contains a visit to every site.  A robot that visits two
distinct sites at times $t,t'\in[0,\lambda]$ needs
$|t-t'|\ge d_{\min}>\lambda$.  Hence at most $k<n$ sites are visited in
$[0,\lambda]$, a contradiction.

\textbf{Tree notation.} For a finite nonempty set $A$ of points of $T$, usually sites, let
$T[A]$ be the minimal connected subtree of $T$ spanning $A$; define
$X[A]$ in the same way for any finite metric tree $X$. For a compact
subtree $S\subseteq T$, $\len(S)$ denotes its total length. When a subtree $S$ is rooted at
$a\in S$, write $E(S)$ for the edge set of $S$, and for $e\in E(S)$
write $S-e$ for $S$ with the open edge $e$ (its interior, excluding
both endpoints) removed. A vertex or site is \emph{below} an edge $e$ if it
lies in the component of $S-e$ not containing $a$. A \emph{closed depot
tour} in $S$ starts and ends at $a$; $\len(P)$ denotes its length,
counting repeated edge traversals. In particular, a depth-first tour
of $S$ has length $2\sum_{e\in E(S)}\ell_e$.

A \emph{depot curve} is a 1-Lipschitz map $\gamma:[\alpha,\beta]\to T$
with $\gamma(\alpha)=\gamma(\beta)=a$; its duration is
$\dur(\gamma):=\beta-\alpha$. Traversing a closed depot tour $P$ at unit
speed gives a depot curve of duration $\len(P)$. Concatenating depot
curves gives a depot curve, and durations add. The image of any
1-Lipschitz map $[\alpha,\beta]\to T$ is a compact subtree of length at
most $\beta-\alpha$, because 1-Lipschitz maps do not increase
one-dimensional Hausdorff measure.

\begin{lemma}[Elementary tree facts]\label{tree:lem:treefacts}
Let $S=T[A]$ and root $S$ at some $a\in A$. Then (i) every leaf of $S$
belongs to $A$; (ii) $\max_{x\in S}d(a,x)=\max_{v\in A}d(a,v)$; and
(iii) if an edge $e$ is removed from $S$, the component of $S-e$ not
containing $a$ contains a site of $A$.
\end{lemma}

\begin{proof}
If a leaf of $S$ were not in $A$, its incident edge could be deleted while
preserving a connected subtree spanning $A$.  A farthest point from $a$ can
be chosen to be a leaf, proving (ii), and the same minimality argument gives
(iii).
\end{proof}

\subsection{Guarding a depot}

\textbf{The depot guard.} Let $f$ be a schedule, with any number of robots, on a finite metric
tree $X$, and let $a\in X$ satisfy $0\in\Vis(a)$ and $L_a\le P$ for some
$P>0$. Define $g(t):=\min\{|t-s|:s\in\Vis(a)\}$, $t\ge0$.
The minimum exists because $\Vis(a)$ is closed and nonempty.

\begin{lemma}[Depot guard]\label{prelim:lem:guard}
(i) For every $t\ge0$, some robot $r$ satisfies
$d(a,f_r(t))\le g(t)\le P/2$. (ii) For every $\Delta>0$ and every
integer $N\ge1$,
\[
\frac1\Delta\int_0^\Delta\sum_{j=0}^{N}g(\theta+j\Delta)\,d\theta
\le\frac{(N+1)P}{4}+\frac{P^2}{4\Delta}.
\]
\end{lemma}

\begin{proof}
The set $\Vis(a)$ is unbounded because $L_a<\infty$. Hence
$[0,\infty)\setminus\Vis(a)$ is a countable disjoint union of bounded
open gaps $(\alpha,\beta)$ with $\alpha,\beta\in\Vis(a)$. Every closed
subinterval of a gap is visit-free, so $\beta-\alpha\le L_a\le P$.

(i) Choose $s\in\Vis(a)$ with $|t-s|=g(t)$. Some robot $r$ is at $a$
at time $s$, so $d(a,f_r(t))\le|t-s|$. Moreover $g=0$ on $\Vis(a)$, and
$g(t)=\min\{t-\alpha,\beta-t\}\le P/2$ on a gap $(\alpha,\beta)$.

(ii) The function $g$ is continuous. With $t=\theta+j\Delta$, the
left side equals $\frac1\Delta\int_0^{(N+1)\Delta}g(t)\,dt$. The
integral of $g$ over a gap $(\alpha,\beta)$ is
$(\beta-\alpha)^2/4\le P(\beta-\alpha)/4$. The gaps contained in
$[0,(N+1)\Delta]$ have total length at most $(N+1)\Delta$. Since
$0\in\Vis(a)$, at most one further gap meets this interval, and it
contributes at most $P^2/4$.
\end{proof}

\subsection{Removing a robot from a guarded ball}
The robot near the depot need not be the same at all times. We can nevertheless remove one robot if we contract the guarded ball and ask only that visits outside it be preserved.

\textbf{Quotient trees.} Let $X$ be a finite metric tree, $a\in X$, $R_{\mathcal B}>0$, and
$\mathcal B:=\{x\in X:d(a,x)\le R_{\mathcal B}\}$.  After subdividing edges at
distance exactly $R_{\mathcal B}$ from $a$, the ball $\mathcal B$ is a
connected union of whole edges.  Contracting it to a
single point $o$ gives a finite metric tree $X/\mathcal B$, with quotient
map $\pi:X\to X/\mathcal B$.  The ball is convex, so every tree path
meets it in one sub-path or not at all, which $\pi$ collapses to $o$. Thus (Q1) $\pi$ is 1-Lipschitz and injective on $X\setminus\mathcal B$;
(Q2) for $x,y\in X$, $\pi$ maps the tree path $[x,y]$ onto the tree path
$[\pi x,\pi y]$, and $d(\pi x,\pi y)=d(x,y)$ if
$[x,y]\cap\mathcal B=\varnothing$; (Q3) $d(o,\pi x)=d(a,x)-R_{\mathcal B}$
for every $x\notin\mathcal B$. Indeed, the path $[a,x]$ leaves $\mathcal B$ at distance exactly
$R_{\mathcal B}$ from $a$.

\begin{lemma}[Removing a robot]\label{prelim:lem:remove}
Let $X$ be a finite metric tree, $a\in X$ and $P>0$, and let $f$ be a
$k'$-robot schedule on $X$ with $0\in\Vis(a)$ and $L_a\le P$.  Let
$\mathcal B:=\{x\in X:d(a,x)\le P/2\}$, with quotient map
$\pi:X\to X/\mathcal B$ and contracted point $o$.
(i) If $k'=1$, the robot stays in $\mathcal B$. (ii) If $k'\ge2$, there is a $(k'-1)$-robot schedule $f'$ on
$X/\mathcal B$ such that, whenever $f_r(t)\notin\mathcal B$, some robot of
$f'$ is at $\pi(f_r(t))$ at time $t$.  In particular, for every
$x\in X\setminus\mathcal B$, the latency of $\pi x$ under $f'$ is at most
$L_x$.
\end{lemma}

\begin{proof}
By Lemma~\ref{prelim:lem:guard}(i), at every time some robot lies in
$\mathcal B$.  This proves (i).

For (ii), put $\hat f_r:=\pi\circ f_r$.  These maps are 1-Lipschitz by
(Q1), and at every time some $\hat f_r$ equals $o$, because
$\pi^{-1}(o)=\mathcal B$.

\textbf{Excursions.} For each robot $r$, the set $\{t\ge0:\hat f_r(t)\ne o\}$ is relatively
open in $[0,\infty)$.  Its connected components are the \emph{excursions}
of $r$; each is an interval $(\alpha,\beta)$ or $[0,\beta)$ with
$\beta\le\infty$, and $\hat f_r=o$ at every finite endpoint that does
not belong to it.
Each excursion contains a rational, so the family $\mathcal J$ of all
excursions is countable.  Since some robot is at $o$ at every time, no
time lies in more than $k'-1$ excursions.

\textbf{Colouring.} We colour $\mathcal J$ with $k'-1$ colours so that intersecting excursions
receive different colours.  For a finite subfamily, process the
excursions by nondecreasing left endpoint.  Every earlier excursion that
meets the current one contains all points slightly to the right of the
current left endpoint.  Together with the current one there are at most
$k'-1$ of them, so at most $k'-2$ colours are blocked.  For all of
$\mathcal J$, enumerate it.  The valid colourings of the first $n'$
excursions, for $n'=1,2,\ldots$, form a finitely branching tree with
nonempty levels, and K\"onig's lemma yields a colouring of all of
$\mathcal J$.  It is valid because every conflict involves only two
excursions.

\textbf{The new robots.} Robot $c$ of $f'$ is at $\hat f_r(t)$ if $t$ lies in an excursion of
robot $r$ with colour $c$, and at $o$ otherwise; at most one excursion of
each colour contains $t$.  Let $t_1<t_2$.  If both times lie in one
excursion, $d(f'_c(t_1),f'_c(t_2))\le t_2-t_1$ is inherited from
$\hat f_r$.  If $t_1$ lies in an excursion $J_1$ of colour $c$ and $t_2$
does not, then $t_2\ge\beta_1:=\sup J_1$ and $\hat f_r(\beta_1)=o$, so
$d(f'_c(t_1),o)\le\beta_1-t_1\le t_2-t_1$.  The remaining cases are the
same, with one or two such terms.  Hence $f'$ is a schedule.

\textbf{Visits are kept.} If $f_r(t)\notin\mathcal B$, then $\hat f_r(t)\ne o$, so $t$ lies in an
excursion of $r$, and the robot of its colour is at $\pi(f_r(t))$ at
time $t$.  Thus every visit to $x\notin\mathcal B$ under $f$ gives a
visit to $\pi x$ under $f'$ at the same time, and every visit-free
interval of $\pi x$ under $f'$ is visit-free for $x$ under $f$.
\end{proof}

\section{An Aspect-Ratio-Independent Approximation on Trees}
\label{sec:tree}
We now prove Theorem~\ref{tree:thm:main}(i); Section~\ref{sec:linear}
proves part (ii), reusing Lemmas~\ref{tree:lem:dyadic}--\ref{tree:lem:charging}. Although $\OPT_k$ appears in the analysis, the algorithm never needs to
know it: all its choices are computed directly from the input.

\subsection{A \texorpdfstring{$k$}{k}-cluster decomposition}

The first ingredient is the depot-separation principle
of~\cite{afshani2021}. We prove it for continuous trajectories by contracting the ball around the heaviest depot.

\begin{lemma}[Separated depots]\label{tree:lem:separated}
Let $k\ge1$, let $\lambda\ge0$, and let
$s_0,\ldots,s_k$ be $k+1$ points of a finite metric tree $X$, with
weights $w_0\ge w_1\ge\cdots\ge w_k>0$. If
\begin{equation}
d(s_i,s_j)>\frac{k\lambda}{w_i}
\qquad(0\le i<j\le k),
\label{tree:eq:sep}
\end{equation}
then every $k$-robot schedule on $X$ satisfies
$\max_{0\le i\le k}w_iL_{s_i}\ge2\lambda$.
\end{lemma}

\begin{proof}
We use induction on $k$, for all finite metric trees $X$ at once.  The
case $\lambda=0$ is immediate, so let $\lambda>0$.  Suppose that some
$k$-robot schedule on $X$ has $\max_iw_iL_{s_i}<2\lambda$, and fix $C$
with $0<C<2\lambda$ and $w_iL_{s_i}\le C$ for every $i$.  Restart the
schedule at a visit to $s_0$, and put $P:=C/w_0$, so that
$L_{s_0}\le P$.  Let $\mathcal B:=\{z\in X:d(s_0,z)\le P/2\}$.  Since
$P/2<\lambda/w_0$ and $d(s_0,s_j)>k\lambda/w_0$ for $j\ge1$, no $s_j$ with
$j\ge1$ lies in $\mathcal B$.

If $k=1$, the robot stays in $\mathcal B$ by
Lemma~\ref{prelim:lem:remove}(i).  It never visits $s_1$, so
$L_{s_1}=\infty$, a contradiction.

Let $k\ge2$.  Lemma~\ref{prelim:lem:remove}(ii) gives a $(k-1)$-robot
schedule on $X':=X/\mathcal B$ under which the points $s'_j:=\pi(s_j)$
satisfy $w_jL'_{s'_j}\le C$ for $j=1,\ldots,k$, where $L'$ denotes
latency under the new schedule and $d'$ distance in $X'$.  Fix
$1\le i<j\le k$, and put $x:=\lambda/w_0$ and $y:=\lambda/w_i$, so
$x\le y$.  By (Q2) and (Q3), $d'(s'_i,s'_j)$ equals $d(s_i,s_j)$ if the
tree path $[s_i,s_j]$ misses $\mathcal B$, and
$d(s_i,s_0)+d(s_0,s_j)-P$ otherwise.  In the first case
$d'(s'_i,s'_j)>ky\ge(k-1)y$.  In the second case, each of $d(s_i,s_0)$
and $d(s_0,s_j)$ exceeds $kx$, their sum is at least $d(s_i,s_j)>ky$,
and $P<2x$.  Hence
\[
d'(s'_i,s'_j)>\max\{2kx,\,ky\}-2x\ge(k-1)y,
\]
where the last step uses $2kx-2x\ge(k-1)y$ if $y\le2x$, and
$ky-2x\ge(k-1)y$ if $y\ge2x$.

Thus $s'_1,\ldots,s'_k$, with weights $w_1\ge\cdots\ge w_k$, satisfy
\eqref{tree:eq:sep} for $k-1$ robots and the same $\lambda$.  By
induction, $\max_jw_jL'_{s'_j}\ge2\lambda>C$, a contradiction.
\end{proof}

This suggests a simple clustering rule, in the spirit of the
decreasing-weight assignment of~\cite{afshani2021} but applied to
individual sites.  Order the sites by
nonincreasing weight, breaking ties by any fixed rule, and for a
parameter $\lambda\ge0$ scan them in this order: the first site becomes
a depot, and a site $v$ is assigned to the first existing depot $a$
satisfying
\begin{equation}
d(a,v)\le\frac{k\lambda}{w_a};
\label{tree:eq:cover}
\end{equation}
otherwise $v$ becomes a new depot, and the run fails if a $(k+1)$st
depot is created.  Only the $O(n^2)$ critical values $\lambda=0$ and
$\lambda=w_ud(u,v)/k$ ($u,v\in\mathcal V$) can change the outcome, so we
test them all and choose the smallest one at which the run succeeds.

\begin{lemma}[Greedy clusters]\label{tree:lem:clusters}
The algorithm produces at most $k$ clusters
$A_1,\ldots,A_m$, with depots $a_1,\ldots,a_m$, such that for every
$v\in A_i$,
\begin{equation}
w_v\le w_{a_i},
\qquad
d(a_i,v)\le
\frac{k}{2}\frac{\OPT_k}{w_{a_i}}.
\label{tree:eq:radius}
\end{equation}
\end{lemma}

\begin{proof}
Suppose the greedy run fails at a value $\lambda$, and let
$s_0,\ldots,s_k$ be the first $k+1$ depots created, with weights
$w_i:=w_{s_i}$.  These weights are nonincreasing, and when $s_j$ was created it failed the test against every
earlier depot.  Hence
\[
        d(s_i,s_j)>\frac{k\lambda}{w_i}
        \qquad(i<j).
\]
The inequalities are strict, so they remain valid for some
$\lambda'>\lambda$ sufficiently close to $\lambda$.  By
Lemma~\ref{tree:lem:separated},
\[
    \OPT_k\ge2\lambda'>2\lambda.
\]
Thus the run cannot fail at $\lambda=\OPT_k/2$.

Every comparison in \eqref{tree:eq:cover} is of the form
$\lambda\ge c$ for a critical value $c=w_ad(a,v)/k$, so each test is
non-strict and right-continuous in $\lambda$: the greedy assignment,
and hence the run's success or failure, is unchanged as $\lambda$
increases up to the next critical value, which is why checking only
these values suffices and why success at $\OPT_k/2$ is inherited by
the largest critical value not exceeding it.  Since the run succeeds at
$\OPT_k/2$, some successful critical value is at most $\OPT_k/2$.
If $\lambda^*$ is the smallest successful one, then
\[
        \lambda^*\le\frac{\OPT_k}{2}.
\]
Consequently, every site assigned to depot $a_i$ satisfies
\[
        d(a_i,v)
        \le\frac{k\lambda^*}{w_{a_i}}
        \le\frac{k}{2}\frac{\OPT_k}{w_{a_i}}.
\]
The weight inequality follows from the processing order.
\end{proof}

By Lemma~\ref{tree:lem:treefacts}, the same bound holds for the radius of the
entire cluster subtree:
\begin{equation}
R_i:=\max_{x\in T[A_i]}d(a_i,x)
\le\frac{k}{2}\frac{\OPT_k}{w_{a_i}}.
\label{tree:eq:tree-radius}
\end{equation}

\subsection{Scheduling tours for power-of-two turnover times}

We adapt a tree-scheduling idea of~\cite{bosman2022}: an edge is
charged by the smallest turnover time below it, and a depth-first tour
is recursively split, assigning vertices to residue classes modulo
powers of two. A bound on the average tour length would still allow one long tour to delay the next visit to the depot. We therefore bound each tour separately. In the proof, a day denotes a tour index, not a unit of travel time.

\begin{lemma}[Recursive tree scheduler]\label{tree:lem:dyadic}
Let $S$ be a finite tree rooted at a depot $a$.  Give every non-root vertex
$x$ a turnover time $\tau_x\in\{1,2,4,8,\ldots\}$ such that turnover times are nondecreasing along every path away from $a$.
Define $q(e):=\min\{\tau_x:x\text{ lies below }e\}$ and
$\Psi:=2\sum_{e\in E(S)}\ell_e/q(e)$, and let $R_S:=\max_{x\in S}d(a,x)$.
Then there is a sequence of closed depot tours
$P_0,P_1,\ldots$ with $P_{t+\tau_{\max}}=P_t$ for all $t$, where
$\tau_{\max}:=\max_x\tau_x$, such that
(i) every vertex $x$ is visited in every $\tau_x$ consecutive tours;
and (ii) every tour satisfies $\len(P_t)\le2(\Psi+R_S)$.
The sequence has a representation of polynomial size.
\end{lemma}

\begin{proof}
All sums over a walk count edge occurrences with multiplicity.  The recursion
has two roles: balanced splits choose compatible residue classes for the
turnover times, while edge contractions are charged to a load invariant that
later pays for the subtree connecting all vertices due on one day.

\paragraph{Balanced splitting.}
For a walk $W$, define
\[
        \mu(W):=
        \sum_{\text{edge occurrences }e\text{ in }W}
        \frac{\ell_e}{q(e)}.
\]
If $W$ contains an edge, traverse it until the running $\mu$-mass first
reaches or passes $\mu(W)/2$, and delete that edge occurrence.  The
portions before and after the deleted occurrence are walks $W^0,W^1$
satisfying
\begin{equation}
\mu(W^0),\mu(W^1)\le\frac12\mu(W).
\label{tree:eq:balanced}
\end{equation}

\paragraph{Recursive assignment.}
Take a closed depth-first walk $W^\circ$ of $S$ starting at $a$, so every
edge occurs exactly twice.  A recursion node stores
\[
        (W,U,h,b),
\]
where $W$ is a walk in the tree obtained after contractions made by its
ancestors, $U$ is the set of still-unassigned original vertices represented
on $W$, $h\ge0$, and
$b\in\{0,\ldots,2^h-1\}$.  The root is
\[
        (W^\circ,V(S)\setminus\{a\},0,0).
\]
At a node $(W,U,h,b)$, let
\[
        \mathcal X:=\{x\in U:\tau_x=2^h\}.
\]
Assign every vertex of $\mathcal X$ to days
\begin{equation}
t\equiv b\pmod{2^h}.
\label{tree:eq:residue}
\end{equation}
Let $Y$ be the set of current edges appearing in $W$ with
$q(e)=2^h$.  Contract all edges of $Y$, call the resulting walk
$\overline W$, and remove $\mathcal X$ from $U$.

If no unassigned vertex remains, stop.  If $\overline W$ has no edge, pass
all remaining vertices to the single child
\[
        (\overline W,U,h+1,b).
\]
Otherwise split $\overline W$ according to
\eqref{tree:eq:balanced}.  Every remaining vertex is represented in at
least one child walk; assign it to one such child, breaking ties
arbitrarily.  The two children receive the residue classes
\begin{equation}
b\pmod{2^{h+1}}
\qquad\text{and}\qquad
(b+2^h)\pmod{2^{h+1}}.
\label{tree:eq:children}
\end{equation}

At level $h$, every surviving edge satisfies $q(e)\ge2^h$ and every
unassigned vertex satisfies $\tau_x\ge2^h$.  Hence each vertex survives
until level $h$ with $2^h=\tau_x$ and is assigned there.  Moreover, the
two residues in \eqref{tree:eq:children} partition the parent's residue
class.  For each day $t$, the active recursion nodes therefore form a
single root-to-leaf chain, and every vertex $x$ belongs to one residue
class modulo $\tau_x$.

It remains to show that all vertices assigned to one day can be joined by
a short depot tour.

\paragraph{Load invariant.}
Consider a recursion node at level $h$.  Let $F$ be the set of original
edges contracted at its strict ancestors, and write
\[
        \ell(F):=\sum_{e\in F}\ell_e.
\]
We claim
\begin{equation}
\ell(F)+2^h\mu(W)\le\Psi.
\label{tree:eq:loadinv}
\end{equation}

At the root,
\[
        \mu(W^\circ)
        =2\sum_e\frac{\ell_e}{q(e)}
        =\Psi.
\]
Suppose \eqref{tree:eq:loadinv} holds at $(W,U,h,b)$, and let $Y$ be the
edges contracted there.  Since each edge in $Y$ has $q(e)=2^h$ and
appears in $W$,
\begin{equation}
\ell(Y)
\le
2^h\bigl(\mu(W)-\mu(\overline W)\bigr).
\label{tree:eq:Ycharge}
\end{equation}
If $W^c$, $c\in\{0,1\}$, is a child walk produced by a balanced split,
then $\mu(W^c)\le\mu(\overline W)/2$, and therefore
\[
\begin{aligned}
        \ell(F\cup Y)+2^{h+1}\mu(W^c)
        &\le
        \ell(F)+\ell(Y)+2^h\mu(\overline W)\\
        &\le
        \ell(F)+2^h\mu(W)\\
        &\le\Psi.
\end{aligned}
\]
If $\overline W$ has no edge, the child's mass is zero and the same
conclusion follows directly from \eqref{tree:eq:Ycharge}.  Thus
\eqref{tree:eq:loadinv} holds throughout the recursion.

\paragraph{Connecting the vertices due on one day.}
Fix a day $t$ and follow its active root-to-leaf chain.  If no vertex is
due, take the empty tour.  Otherwise let $N^\star$ be the deepest active
node with a nonempty set $\mathcal X$.  Every due vertex is assigned at an
active node with nonempty $\mathcal X$, hence at $N^\star$ or at an
ancestor of $N^\star$.  Choose a vertex $x$ assigned at $N^\star$, and let
$[a,x]$ be the original tree path from $a$ to $x$.

Consider an active node $N$ at level $h$ that is $N^\star$ or one of its
ancestors.  Let $F_N$ be the set of edges contracted at strict ancestors
of $N$, so that its walk $W$ lies in the tree obtained by contracting
$F_N$.  The vertex $x$ is unassigned at $N$ or assigned at $N$, so it is
represented on $W$.  Let $z$ be the point of the image of $W$ closest to
the root.  The image is connected, so $z$ lies on the contracted root
path to every point of it; in particular $z$ lies on the image of
$[a,x]$.

Let $y$ be assigned at $N$.  Every edge on the contracted path from $z$
to $y$ occurs in $W$, so $q(e)\ge2^h$ by the level invariant.  Since $y$
lies below such an edge, also $q(e)\le\tau_y=2^h$.  Hence every edge on
that path belongs to the set $Y$ contracted at $N$.  Now let $Q_y$ be the
original tree path from $y$ to the nearest point of $[a,x]$; it shares no
edge with $[a,x]$.  Its edges outside $F_N$ are edges of the contracted
root path to $y$, which runs from the root to $z$ and then from $z$ to
$y$.  The first part lies on the image of $[a,x]$ and so contains no edge
of $Q_y$.  Therefore every edge of $Q_y$ lies in $F_N$ or in the set $Y$
contracted at $N$.

Now let $F:=F_{N^\star}$, let $Y$ be the set contracted at $N^\star$, and
let $h$ be the level of $N^\star$.  For every ancestor $N$ of $N^\star$,
the edges contracted at or above $N$ lie in $F$.  Hence the minimal
subtree spanning the depot and all vertices due on day $t$ is contained
in $[a,x]\cup\bigcup_yQ_y$, whose edges lie in
\[
        F\cup Y\cup E([a,x]).
\]
Since every edge of $Y$ has $q(e)=2^h$ and appears in the walk of
$N^\star$,
\[
        \ell(F)+\ell(Y)
        \le
        \ell(F)+2^h\mu(W)
        \le\Psi
\]
by \eqref{tree:eq:loadinv}.  Also $d(a,x)\le R_S$.  Hence the minimal
subtree has length at most
\[
        \Psi+R_S.
\]
Let $P_t$ be its depth-first traversal from $a$, with children visited in
a fixed order.  It is a closed depot tour of length at most
\[
        2(\Psi+R_S),
\]
and it passes through every vertex due on day $t$.  A vertex $x$ is due
exactly on the days in one residue class modulo $\tau_x$, so this proves
(i) and (ii).

\paragraph{Succinct representation.}
Every genuine balanced split deletes one edge occurrence, while
$W^\circ$ contains only $2|E(S)|$ occurrences.  The resulting recursion
therefore has only polynomially many branching nodes.  Once no edge
remains, a unary chain has length at most
$\log_2\tau_{\max}$, and every vertex is assigned exactly once.  Since the
turnover times are powers of two given in binary, the resulting recursion
tree has polynomial size.

For each assigned vertex we store its residue class modulo $\tau_x$.
Given a day $t$, modular arithmetic identifies the due vertices; their
minimal rooted subtree can then be constructed and traversed in polynomial
time.  Every $\tau_x$ divides $\tau_{\max}$, so the due set, and hence
$P_t$, depends only on $t\bmod\tau_{\max}$.  The hypothesis that turnover
times are nondecreasing away from $a$ is not used in this proof; it
ensures $q(e)=\tau_x$ for the edge $e$ entering $x$, which is how the
lemma is applied in Section~\ref{tree:sec:frame}.  Thus the periodic tour sequence has a polynomial-size
representation.
\end{proof}

\subsection{One robot inside one cluster}
\label{tree:sec:frame}

We use one such tour in each frame. The heaviest sites are served separately, at the same offset in every frame.

Fix a cluster $A$ with depot $a$ and depot weight $\bar w:=w_a$; we
only use that $A$ is a set of sites with $a\in A$ and $w_v\le\bar w$ for
every $v\in A$.  Normalize all weights by $\bar w$, writing
$\tilde w_v:=w_v/\bar w$, so $\tilde w_a=1$ and $\tilde w_v\le1$ for every
$v\in A$.  Put $S:=T[A]$ and $R:=\max_{x\in S}d(a,x)$, and call a site
\emph{high} if $\tilde w_v\ge1/3$ and \emph{low} otherwise.

For the high sites, let $T_H$ be the minimal subtree spanning $a$ and all
high sites, and let $Q$ be a closed depth-first tour of $T_H$.  Write
\begin{equation}
B:=\len(Q)=2\sum_{e\in E(T_H)}\ell_e.
\label{tree:eq:B}
\end{equation}
The same tour $Q$ is used in every frame.

For every low site $v$, let $p_v$ be the smallest power of two satisfying
\begin{equation}
p_v\ge\frac{1}{3\tilde w_v}.
\label{tree:eq:pv}
\end{equation}
Then
\begin{equation}
p_v\ge2,
\qquad
\tilde w_vp_v<\frac23.
\label{tree:eq:pvbound}
\end{equation}

Let $T_L$ be the minimal subtree spanning $a$ and all low sites.  For every
non-root vertex $x$ of $T_L$, define
$\tau_x:=\min\{p_v:v\text{ is a low site at or below }x\}$.
These values are powers of two and are nondecreasing away from the root.
For an edge $e$ entering $x$, write
$p^L_e:=\tau_x=\min\{p_v:v\text{ is a low site below }e\}$.
Define
\begin{equation}
\Phi_L:=2\sum_{e\in E(T_L)}\frac{\ell_e}{p^L_e},
\qquad
R_L:=\max_{x\in T_L}d(a,x).
\label{tree:eq:PhiL}
\end{equation}

Lemma~\ref{tree:lem:dyadic}, applied to $T_L$ with $q=p^L_e$ (so
$\Psi=\Phi_L$ and $R_S=R_L$), gives closed depot tours
$P_0,P_1,\ldots$ such that every low site $v$ is visited in every $p_v$
consecutive tours and
\begin{equation}
\len(P_t)\le D,
\qquad
D:=2(\Phi_L+R_L).
\label{tree:eq:D}
\end{equation}
If there are no low sites, take $D=0$ and every $P_t$ empty.

Frame $t$ has length $M:=B+D$.  During the frame the robot traverses $Q$, then
$P_t$, and then waits at $a$.

\begin{lemma}[Frame latency]\label{tree:lem:framelatency}
Every $v\in A$ satisfies $\tilde w_vL_v\le M$ in normalized weights, that is,
$w_vL_v\le\bar wM$ in the original weights.
\end{lemma}

\begin{proof}
A high site has a fixed occurrence on $Q$ at the same offset in every
frame, so its inter-visit gaps are at most $M$; its initial gap is also at
most $M$.  Since $\tilde w_v\le1$, its weighted latency is at most $M$.

Now let $v$ be low.  It is visited in every $p_v$ consecutive low tours,
and all low-tour visits in one frame lie inside a time interval of width
$D$.  Hence
\[
        L_v\le p_vM+D.
\]
The same bound covers the initial gap.  Using
\eqref{tree:eq:pvbound}, $\tilde w_v<1/3$, and $D\le M$,
\[
        \tilde w_vL_v
        \le \tilde w_vp_vM+\tilde w_vD
        <\frac23M+\frac13D
        \le M.
\]
\end{proof}

\subsection{One edge load controls the frame}

An edge may occur both on the fixed tour and on a low-site tour. We show that the shortest period below the edge accounts for both uses.

For every high site set $p_v:=1$.  Root the cluster tree $S$ at $a$ and,
for every edge $e$, define
\begin{equation}
p_e:=\min\{p_v:v\text{ is a cluster site below }e\}.
\label{tree:eq:pe}
\end{equation}
The minimum exists by Lemma~\ref{tree:lem:treefacts}.  Define the cluster
load
\begin{equation}
\Phi:=2\sum_{e\in E(S)}\frac{\ell_e}{p_e}.
\label{tree:eq:Phi}
\end{equation}

\begin{lemma}[Structural frame bound]\label{tree:lem:structural}
The frame length satisfies
\begin{equation}
M\le2\Phi+2R.
\label{tree:eq:structural}
\end{equation}
\end{lemma}

\begin{proof}
Since $M=B+2\Phi_L+2R_L$ and $R_L\le R$, it suffices to show
\[
        B+2\Phi_L\le2\Phi.
\]
Consider an edge $e$.  If a high site lies below it, then $p_e=1$ and
$e\in T_H$, so its contribution to $B$ is $2\ell_e$.  If low sites also lie
below it, then $p^L_e\ge2$, so its contribution to $2\Phi_L$ is at most
$2\ell_e$.  Thus the total is at most $4\ell_e$, exactly its coefficient
in $2\Phi$.

If no high site lies below $e$, then $e\notin T_H$ and
$p_e=p^L_e$.  Its coefficient in $B+2\Phi_L$ is then exactly
$4/p_e$, again its coefficient in $2\Phi$.  Summing over the edges proves
the claim.
\end{proof}

\subsection{Charging the load to an arbitrary \texorpdfstring{$k$}{k}-robot schedule}

We now relate $\Phi$ to the global optimum, the step that removes
the dependence on the aspect ratio, returning to the original,
unnormalized weights in the cluster, where the depot has weight
$\bar w$ and the periods $p_v$ remain those defined above.

\begin{lemma}[Charging]\label{tree:lem:charging}
Let $A$, $a$, $\bar w$, $S$ and $\Phi$ be as above.  Let $C>0$ and let
$f$ be a schedule with $w_vL_v\le C$ for every $v\in A$.
Put $\Delta:=3C/\bar w$, fix $\theta\ge0$ and an integer $N\ge1$, and write
$t_j:=\theta+j\Delta$ and $I_j:=[t_j,t_{j+1}]$.
Suppose that for every $j<N$, $W_j$ is a depot curve that passes through
every site of $A$ visited during $I_j$.  Then
\begin{equation}
N\Phi-2\len(S)\le\sum_{j=0}^{N-1}\dur(W_j).
\label{tree:eq:charging}
\end{equation}
\end{lemma}

\begin{proof}
For an edge $e$ and a curve $\gamma:[\alpha,\beta]\to T$, let
$\occ_e(\gamma)$ be the Lebesgue measure of
$\{t\in[\alpha,\beta]:\gamma(t)\in\operatorname{int}(e)\}$, the time
$\gamma$ spends inside $e$. We first bound the time that a depot curve spends inside one edge.
Let $\gamma$ be a depot curve, and let $e=[u,u']$ be an edge of $S$ with
$u$ nearer to $a$.  Suppose $\gamma$ passes through a site below $e$.
Its image is connected and contains $a$ and that site, so $\gamma$
reaches $u'$.  Let $\zeta_2$ be the first time with $\gamma(\zeta_2)=u'$
and $\zeta_1$ the last time before $\zeta_2$ with $\gamma(\zeta_1)=u$.
On $(\zeta_1,\zeta_2)$ the curve avoids $u$ and $u'$, so it stays in one
component of $T\setminus\{u,u'\}$ whose closure contains both points.
That component is $\operatorname{int}(e)$, and $\zeta_2-\zeta_1\ge\ell_e$
because $\gamma$ is 1-Lipschitz.  Symmetrically, let $\zeta_3$ be the
last time with $\gamma(\zeta_3)=u'$ and $\zeta_4$ the first time after
$\zeta_3$ with $\gamma(\zeta_4)=u$, which exists since $\gamma$ ends at
$a$.  The intervals $(\zeta_1,\zeta_2)$ and $(\zeta_3,\zeta_4)$ are
disjoint because $\zeta_2\le\zeta_3$, so
\begin{equation}
\occ_e(\gamma)\ge2\ell_e.
\label{tree:eq:occ}
\end{equation}
Interiors of distinct edges are disjoint, so also
$\sum_e\occ_e(\gamma)\le\dur(\gamma)$.

\textbf{Visits in blocks of slabs.} For every $v\in A$ we have $\bar w/w_v\le3p_v$: a high site has $p_v=1$
and normalized weight at least $1/3$, and a low site satisfies
\eqref{tree:eq:pv}.  Fix an edge $e$ of $S$ and choose a site $v_e$ below
it with $p_{v_e}=p_e$.  Split $\{0,\ldots,N-1\}$ into
$\lfloor N/p_e\rfloor$ blocks of $p_e$ consecutive indices and a
remainder.  The union of the slabs in one block is a closed interval of
length $p_e\Delta=3p_eC/\bar w\ge C/w_{v_e}\ge L_{v_e}$,
so by Lemma~\ref{prelim:lem:window} it contains a visit to $v_e$.  Some
$W_j$ in the block therefore passes through $v_e$, and
$\occ_e(W_j)\ge2\ell_e$ by \eqref{tree:eq:occ}.

\textbf{Summing.} Combining the two paragraphs,
\[
        \sum_{j=0}^{N-1}\dur(W_j)
        \ge\sum_{e\in E(S)}\sum_{j=0}^{N-1}\occ_e(W_j)
        \ge\sum_{e\in E(S)}2\ell_e\left\lfloor\frac{N}{p_e}\right\rfloor
        \ge\sum_{e\in E(S)}2\ell_e\left(\frac{N}{p_e}-1\right),
\]
and the right-hand side equals $N\Phi-2\len(S)$.
\end{proof}

The charging lemma leaves us free to choose the depot curve in each slab. We first close each robot's trace separately.

\begin{lemma}[Slab crossing]\label{tree:lem:crossing}
Let $A$ be a cluster with depot $a$ of weight $\bar w$, and let $R$ be the
radius of $S=T[A]$ defined in Section~\ref{tree:sec:frame}.  Then
\begin{equation}
\bar w\Phi\le\Bigl(3k+\frac12\Bigr)\OPT_k+(2k-2)\bar wR.
\label{tree:eq:crossing}
\end{equation}
\end{lemma}

\begin{proof}
Fix $C>\OPT_k$ with $C>0$, choose a $k$-robot schedule $f$ for the full
instance of cost at most $C$, and restart it at a visit to $a$.  Set
\begin{equation}
P:=\frac{C}{\bar w},
\qquad
\Delta:=3P.
\label{tree:eq:slab}
\end{equation}
Then $L_a\le P$.  Let $g$ be the function of
Lemma~\ref{prelim:lem:guard} for the point $a$.  Fix
$\theta\in[0,\Delta)$, and let $t_j$ and $I_j$ be as in
Lemma~\ref{tree:lem:charging}.

\textbf{One slab.} Let $\mathrm{Rob}_j$ be the set of robots that visit a site of $A$ during
$I_j$.  For $r\in\mathrm{Rob}_j$, let $\sigma_r$ and $\sigma'_r$ be the
first and last times in $I_j$ at which robot $r$ is at a site of $A$.
Choose $\alpha_r\in\{t_j,\sigma_r\}$ minimizing $d(a,f_r(\alpha_r))$
and $\beta_r\in\{\sigma'_r,t_{j+1}\}$ minimizing $d(f_r(\beta_r),a)$,
and put $c^{\rm s}_r:=d(a,f_r(\alpha_r))$ and
$c^{\rm e}_r:=d(f_r(\beta_r),a)$.
Let $\omega_r$ go from $a$ to $f_r(\alpha_r)$ along the tree path at unit
speed, follow $f_r$ on $[\alpha_r,\beta_r]$, and return to $a$ along the
tree path.  This is a depot curve through every site of $A$ that robot
$r$ visits during $I_j$, and
$\dur(\omega_r)\le c^{\rm s}_r+\Delta+c^{\rm e}_r$.
Always $c^{\rm s}_r,c^{\rm e}_r\le R$, because $f_r(\sigma_r)$ and
$f_r(\sigma'_r)$ are sites of $A$.  By Lemma~\ref{prelim:lem:guard}(i),
some robot $r^{\rm s}$ satisfies $d(a,f_{r^{\rm s}}(t_j))\le g(t_j)$, and
some robot $r^{\rm e}$ satisfies $d(a,f_{r^{\rm e}}(t_{j+1}))\le
g(t_{j+1})$.  If $r^{\rm s}\in\mathrm{Rob}_j$, then
$c^{\rm s}_{r^{\rm s}}\le g(t_j)$, and if $r^{\rm e}\in\mathrm{Rob}_j$,
then $c^{\rm e}_{r^{\rm e}}\le g(t_{j+1})$.

Let $W_j$ be the concatenation of the curves $\omega_r$,
$r\in\mathrm{Rob}_j$, or the constant curve at $a$ of duration zero if
$\mathrm{Rob}_j$ is empty.  If $|\mathrm{Rob}_j|=k$, then both
$r^{\rm s}$ and $r^{\rm e}$ belong to $\mathrm{Rob}_j$, so
$\dur(W_j)\le k\Delta+(k-1)R+g(t_j)+(k-1)R+g(t_{j+1})$.
If $|\mathrm{Rob}_j|\le k-1$, then $\dur(W_j)\le(k-1)(\Delta+2R)$.  In
both cases
\begin{equation}
\dur(W_j)\le k\Delta+(2k-2)R+g(t_j)+g(t_{j+1}).
\label{tree:eq:Wj}
\end{equation}

\textbf{All slabs.} By Lemma~\ref{tree:lem:charging} and \eqref{tree:eq:Wj},
$N\Phi-2\len(S)\le N(k\Delta+(2k-2)R)+2\sum_{j=0}^{N}g(\theta+j\Delta)$
for every $\theta\in[0,\Delta)$.  The left-hand side does not depend on
$\theta$.  This averaging is deterministic: the bound holds for every shift, so it holds for the mean of the right-hand side. Averaging over $\theta$ and applying
Lemma~\ref{prelim:lem:guard}(ii),
$N\Phi-2\len(S)\le N(k\Delta+(2k-2)R)+(N+1)P/2+P^2/(2\Delta)$.
Divide by $N$ and let $N\to\infty$.  This gives
$\Phi\le3kP+(2k-2)R+P/2$, that is,
$\bar w\Phi\le(3k+\frac12)C+(2k-2)\bar wR$.
Letting $C\downarrow\OPT_k$ proves the lemma.
\end{proof}

\subsection{Putting the bounds together}

\begin{proof}[Proof of Theorem~\ref{tree:thm:main}(i)]
If $n\le k$, park one robot at each site.  Otherwise give each greedy
cluster its own robot; a cluster consisting of its depot alone is
served by parking.  For any other cluster $A$ with depot weight $\bar w$,
Lemmas~\ref{tree:lem:clusters} and~\ref{tree:lem:treefacts} give
$\bar wR\le\frac k2\OPT_k$, and
Lemmas~\ref{tree:lem:framelatency}, \ref{tree:lem:structural}
and~\ref{tree:lem:crossing} give, for every $v\in A$,
\[
w_vL_v\le\bar wM\le2\bar w\Phi+2\bar wR\le(6k+1)\OPT_k+(4k-2)\bar wR
\le(2k^2+5k+1)\OPT_k.
\]
The clusters are patrolled simultaneously, so this bounds the cost.

\textbf{Running time and output.} The clustering stage has
$O(n^2)$ rational critical values.  For each value, one greedy scan processes
$n$ sites and compares each site with at most $k$ depots, hence performs
$O(nk)$ depot-distance comparisons.  Exhaustive testing therefore uses
$O(n^3k)$ such comparisons; all tree distances can be precomputed in
polynomial time.  Minimal subtrees and depth-first tours are also computable
in polynomial time, and the tree scheduler of
Lemma~\ref{tree:lem:dyadic} has a polynomial-size residue-class
representation.  Hence both the algorithm and its output representation have
polynomial size.
\end{proof}

\section{A Tree Approximation with Linear Dependence on \texorpdfstring{$k$}{k}}
\label{sec:linear}
In the proof of Lemma~\ref{tree:lem:crossing}, up to $k-1$ robots per
slab pay connections of up to $2R$, and greedy clusters only guarantee
$\bar wR\le k\OPT_k/2$.  We now build clusters for which the paths
connecting a slab to the depot form a subtree of length $O(kC/\bar w)$,
for a trial value $C$ close to $\OPT_k$;
Lemmas~\ref{tree:lem:dyadic}--\ref{tree:lem:charging} apply unchanged.

\subsection{Contracting balls}

Several paths back to the depot may share long segments. We choose the clusters in a succession of contracted trees, but bound the length of the union of these paths in the original tree.

\textbf{The contraction procedure.} For a trial value $C>0$, start with $T_0:=T$, $\pi_0:=\mathrm{id}$, and
the set $U_0:=\mathcal V$ of unassigned sites.  For $i=1,2,\ldots$: if
$U_{i-1}=\varnothing$, stop and \emph{accept} with $m:=i-1$ clusters,
and if $i=k+1$, stop and \emph{reject}; otherwise let $a_i$ be a
heaviest site of $U_{i-1}$, with ties broken by a fixed order, put
$\bar w_i:=w_{a_i}$ and $P_i:=C/\bar w_i$, let
$A_i:=\{v\in U_{i-1}:d_{T_{i-1}}(a_i,\pi_{i-1}v)\le\frac32P_i\}$ and
$U_i:=U_{i-1}\setminus A_i$, and contract the \emph{guard ball}
$\mathcal B_i:=\{x\in T_{i-1}:d_{T_{i-1}}(a_i,x)\le\frac12P_i\}$ to a
point $o_i$, giving $T_i:=T_{i-1}/\mathcal B_i$ with $\pi_i$ the
quotient map composed with $\pi_{i-1}$.
Here $d_{T_i}$ is the distance in $T_i$, and $a_i$ also denotes its image
$\pi_{i-1}(a_i)$, which is justified by (F3) below.  The procedure has
three basic properties. (F1)~$\bar w_1\ge\bar w_2\ge\cdots$, hence
$P_1\le P_2\le\cdots$. (F2)~$w_v\le\bar w_i$ for every $v\in A_i$, so
$A_i$ is a cluster with depot $a_i$ as in Section~\ref{tree:sec:frame}.
(F3)~No site of $U_i$ is mapped into $\mathcal B_i$, as
$\frac12P_i<\frac32P_i$; by induction, $\pi_i$ is injective on $U_i$.

\begin{lemma}[Acceptance]\label{lin:lem:accept}
The contraction procedure accepts every $C>\OPT_k$.
\end{lemma}

\begin{proof}
Let $C>\OPT_k$, and fix a $k$-robot schedule on $T_0=T$ of
cost at most $C$.  We show by induction that whenever stage $i\le k$
starts with $U_{i-1}\ne\varnothing$, some $(k-i+1)$-robot schedule on
$T_{i-1}$ satisfies $w_vL_{\pi_{i-1}v}\le C$ for every $v\in U_{i-1}$.
For $i=1$ this is the fixed schedule.  At stage $i$, restart the schedule
at a visit to $a_i$.  Then $L_{a_i}\le C/\bar w_i=P_i$, so parts (i) and (ii) of Lemma~\ref{prelim:lem:remove}
apply with $X=T_{i-1}$, $a=a_i$ and $P=P_i$, for which
$\mathcal B=\mathcal B_i$.  If $k-i+1=1$, the robot stays in
$\mathcal B_i$.  Every $v\in U_{i-1}$ is visited, so
$\pi_{i-1}v\in\mathcal B_i$ and $v\in A_i$.  Hence $U_i=\varnothing$, and
the procedure accepts at the next step.  If $k-i+1\ge2$, every $v\in U_i$
has $\pi_{i-1}v\notin\mathcal B_i$ by (F3), and (ii) gives the schedule
for stage $i+1$.  Thus the procedure never rejects.
\end{proof}

\subsection{Recovering lengths in the original tree}
Restoring paths separately could charge the same contracted ball once per terminal. Instead we restore the entire spanning subtree and account for its branch points. We need two further properties of the quotient map of Section~\ref{sec:prelim}. For a single contraction $\pi:X\to X/\mathcal B$, we have the following:

(Q4) for a compact subtree $H\subseteq X$,
the set $K:=H\cap\mathcal B$ is connected, $\pi(H)$ is a compact
subtree, and $\len(\pi H)=\len(H)-\len(K)$. If $K\ne\varnothing$, the
point $\pi(K)$ has degree $2+\sum_{x\in K}(\deg_Hx-2)$ in $\pi(H)$,
where $\deg_Hx$ is the number of branches of $H$ at $x$ and the sum
runs over the finitely many $x\in K$ with $\deg_Hx\ne2$. All other
points keep their degrees. (Q5) $\pi(X[Z])=(X/\mathcal B)[\pi Z]$ for
every finite nonempty $Z\subseteq X$.

For (Q4), count the edges of $H$ that leave
the tree $K$. For (Q5), every point of $X[Z]$ lies on the tree path
between two points of $Z$; apply (Q2).

\begin{lemma}[Restoration]\label{lin:lem:restore}
Consider a stage $i$ of the contraction procedure at which $a_i$ is
chosen.  Let $Z\subseteq T$ be a finite nonempty set of points, not
necessarily sites, let $H:=T[\{a_i\}\cup Z]$, and for each $z\in Z$ let
$\hat d_z\ge d_{T_{i-1}}(a_i,\pi_{i-1}z)$.  Then
\begin{equation}
\len(H)\le\sum_{z\in Z}\hat d_z+(i-1)P_i+(|Z|-1)P_i.
\label{lin:eq:restore}
\end{equation}
In particular, $R_i:=\max_{v\in A_i}d(a_i,v)$, which is the radius of
$T[A_i]$ by Lemma~\ref{tree:lem:treefacts}, satisfies
$R_i\le(i+\frac12)P_i$.
\end{lemma}

\begin{proof}
If $H$ is a single point, there is nothing to prove.  Write
$H_l:=\pi_l(H)$ for $0\le l\le i-1$, and $K_l:=H_{l-1}\cap\mathcal B_l$
for $1\le l\le i-1$.

\textbf{The contracted tree.} By (Q5), applied at each stage, $H_{i-1}$ is the minimal subtree of
$T_{i-1}$ spanning $a_i$ and $\pi_{i-1}Z$.  It is contained in the union
of the tree paths from $a_i$ to the points $\pi_{i-1}z$, so
$\len(H_{i-1})\le\sum_z\hat d_z$.  By (Q4),
$\len(H)=\len(H_{i-1})+\sum_{l<i}\len(K_l)$.

\textbf{One removed piece.} Let $K=K_l$ contain more than one point, and let $z_0$ be its point
nearest to $a_l$.  The tree path from $a_l$ to any point of $K$ passes
through $z_0$, so every point of $K$ lies within $P_l/2$ of $z_0$.  The
paths from $z_0$ to the leaves of $K$ cover $K$, and $K$ has
$2+\sum_{x\in K}(\deg_Kx-2)^+$ leaves, where $(\cdot)^+:=\max\{\cdot,0\}$.
Since
$\deg_Kx\le\deg_{H_{l-1}}x$,
\begin{equation}
\len(K_l)\le P_l+\frac{P_l}{2}\sum_{x\in K_l}\bigl(\deg_{H_{l-1}}x-2\bigr)^+.
\label{lin:eq:piece}
\end{equation}
This also holds when $K_l$ has at most one point.  By (F1), the first
terms sum to at most $\sum_{l<i}P_l\le(i-1)P_i$.

\textbf{Tokens.} To pay for the second terms of \eqref{lin:eq:piece}, we keep tokens on
the points of the current tree $H_{l-1}$, so that every point $x$ holds
at least $(\deg_{H_{l-1}}x-2)^+$ tokens.  Every leaf of $H$ lies in
$\{a_i\}\cup Z$, so $\sum_x(\deg_Hx-2)^+$ equals the number of leaves of
$H$ minus two, which is at most $|Z|-1$; we start with that many tokens.
At stage $l$, charge $P_l/2$ to every token in $K_l$, which pays for the
second term of \eqref{lin:eq:piece}.  By (Q4), the point $o_l$ then has
$(\deg_{H_l}o_l-2)^+\le\sum_{x\in K_l}(\deg_{H_{l-1}}x-2)^+$, which is at
most the number of tokens in $K_l$.  Move that many tokens to $o_l$ and
discard the rest.  All other points keep their degrees and tokens.

\textbf{Charges grow geometrically.} For $l\le s$, let $o_l^{(s)}$ be the image of $o_l$ in $T_s$.  We claim
\begin{equation}
d_{T_s}\bigl(o_l^{(s)},\pi_sv\bigr)>P_l
\qquad\text{for every }v\in U_s.
\label{lin:eq:clear}
\end{equation}
For $s=l$ this follows from (Q3), since
$d_{T_{l-1}}(a_l,\pi_{l-1}v)>\frac32P_l$ for $v\in U_l$.  For $s>l$, let
$x:=o_l^{(s-1)}$ and $y:=\pi_{s-1}v$, where $v\in U_s\subseteq U_{s-1}$.
If the tree path $[x,y]$ misses $\mathcal B_s$, the distance does not
change, by (Q2).  Otherwise the image path passes through $o_s$, and by
(Q3) its length is at least $d_{T_{s-1}}(a_s,y)-\frac12P_s>P_s\ge P_l$.

A token that remains after a charge at stage $l$ sits at $o_l$.  It is
charged next at a stage $s>l$ only if $o_l^{(s-1)}\in K_s\subseteq
\mathcal B_s$.  Since $a_s\in U_{s-1}$, \eqref{lin:eq:clear} at stage
$s-1$ gives $d_{T_{s-1}}(o_l^{(s-1)},a_s)>P_l$, while
$o_l^{(s-1)}\in\mathcal B_s$ gives distance at most $P_s/2$.  Hence
$P_s>2P_l$.  The charges to one token therefore form a sequence in which
each term exceeds twice the previous one, and the last term is at most
$P_{i-1}/2\le P_i/2$.  Their sum is less than $P_i$, so the tokens pay at
most $(|Z|-1)P_i$ in total.  This proves \eqref{lin:eq:restore}.

Taking $Z=\{v\}$ for $v\in A_i$, with $\hat d_v=\frac32P_i$ by the
definition of $A_i$, gives $d(a_i,v)\le(i+\frac12)P_i$.
\end{proof}

\subsection{Connecting a slab in the original tree}

In Lemma~\ref{tree:lem:crossing} we closed each trace separately. We now join the traces by a single subtree. The trial value $C$ determines the clusters, whereas the comparison schedule may have any cost bound $C'>\OPT_k$.

\begin{lemma}[Guarded slab]\label{lin:lem:slab}
Let $C$ be an accepted trial value and $1\le i\le m$, and let $\Phi_i$ be
the load \eqref{tree:eq:Phi} of the cluster $A_i$ with depot $a_i$,
computed in $T$ on $S_i:=T[A_i]$.  Then
$\bar w_i\Phi_i\le7(k-1)C+(6k+\frac12)\OPT_k$.
\end{lemma}

\begin{proof}
Fix $C'>\OPT_k$ with $C'>0$, choose a $k$-robot schedule $f$ on $T$ of cost
at most $C'$, and restart it at a visit to $a_i$.  Put $P:=C'/\bar w_i$ and
$\Delta:=3P$, so that $L_{a_i}\le P$, and let $g$ be the function of
Lemma~\ref{prelim:lem:guard} for the point $a_i$.  Fix
$\theta\in[0,\Delta)$, and let $t_j$ and $I_j$ be as in
Lemma~\ref{tree:lem:charging}.

\textbf{One slab.} Let $\mathrm{Rob}_j$ be the set of robots that visit a site of $A_i$
during $I_j$, and let $\sigma_r$ be the first such time for robot $r$.
By Lemma~\ref{prelim:lem:guard}(i), some robot $r^\star$ satisfies
$d(a_i,f_{r^\star}(t_j))\le g(t_j)$.  For $r\in\mathrm{Rob}_j$, put
$\alpha_r:=t_j$ if $r=r^\star$ and $\alpha_r:=\sigma_r$ otherwise.  The
\emph{terminal} of $r$ is $z_r:=f_r(\alpha_r)$, and its \emph{trace} is
$\Gamma_r:=f_r([\alpha_r,t_{j+1}])$.  Let
$Z_j:=\{z_r:r\in\mathrm{Rob}_j\}$ and
\[
Y_j:=T[\{a_i\}\cup Z_j]\cup\bigcup_{r\in\mathrm{Rob}_j}\Gamma_r.
\]
Each trace is a compact subtree of length at most $\Delta$ that contains
its terminal, so $Y_j$ is a compact subtree containing $a_i$.  It
contains every site of $A_i$ visited during $I_j$, because
$\alpha_r\le\sigma_r$.  Let $W_j$ be a unit-speed depth-first traversal
of $Y_j$ from $a_i$; it is a depot curve with $\dur(W_j)=2\len(Y_j)$.

\textbf{Applying Lemma~\ref{lin:lem:restore}.} Use $Z=Z_j$ with the following values.  For the terminal of $r^\star$,
take $\hat d=g(t_j)$; this is valid because $\pi_{i-1}$ is 1-Lipschitz by
(Q1) and maps $a_i$ to $a_i$.  Every other terminal is a site of $A_i$;
take $\hat d=\frac32P_i$, by the definition of $A_i$.  If a point is the
terminal of several robots, either value may be used.  Recall that
$i\le m\le k$.  If $r^\star\in\mathrm{Rob}_j$, then $|Z_j|\le k$ and
\[
\len\bigl(T[\{a_i\}\cup Z_j]\bigr)
\le g(t_j)+\tfrac32(k-1)P_i+(k-1)P_i+(k-1)P_i.
\]
If $r^\star\notin\mathrm{Rob}_j$, then $|Z_j|\le k-1$, and the same
length is at most $\frac32(k-1)P_i+(k-1)P_i+(k-2)P_i$.  Adding the traces gives, in both cases, and trivially when
$\mathrm{Rob}_j$ is empty,
\begin{equation}
\dur(W_j)\le7(k-1)P_i+2k\Delta+2g(t_j).
\label{lin:eq:Wj}
\end{equation}

\textbf{All slabs.} By (F2), Lemma~\ref{tree:lem:charging} applies to the cluster $A_i$, with
$\bar w=\bar w_i$ and $S=S_i$.  Together with \eqref{lin:eq:Wj} it gives
\[
N\Phi_i-2\len(S_i)
\le N\bigl(7(k-1)P_i+2k\Delta\bigr)+2\sum_{j=0}^{N}g(\theta+j\Delta)
\]
for every $\theta\in[0,\Delta)$.  Averaging over $\theta$ with
Lemma~\ref{prelim:lem:guard}(ii), dividing by $N$, and letting
$N\to\infty$ gives
\[
\Phi_i\le7(k-1)P_i+6kP+\tfrac12P.
\]
Multiply by $\bar w_i$ and let $C'\downarrow\OPT_k$.
\end{proof}

\subsection{Capped periods and the proof of part (ii)}

The residue classes describe a schedule succinctly even when its period is large. To list the tours explicitly, we cap the periods of the low sites and bound the resulting increase in frame length.

\textbf{Capped frames.} Let $p_{\rm cap}\ge2$ be a power of two.  For a cluster as in
Section~\ref{tree:sec:frame}, replace every low period $p_v$ by
$\min\{p_v,p_{\rm cap}\}$, keeping $T_H$, $Q$ and $T_L$.  The turnover
times become $\min\{\tau_x,p_{\rm cap}\}$.  These are still powers of two,
nondecreasing away from $a$, and they divide $p_{\rm cap}$, so
Lemma~\ref{tree:lem:dyadic} applies and the new tours satisfy
$P_{t+p_{\rm cap}}=P_t$.  Write $M^{\rm cap}$ for the new frame length and $\Phi$ for the original load.

For a low site, the proof of Lemma~\ref{tree:lem:framelatency} uses only
 $\tilde w_v<1/3$, $\tilde w_vp_v<2/3$ (in normalized weights), and that $v$ lies on a
tour in every $p_v$ consecutive frames.  All three persist with the
smaller periods, so $w_vL_v\le\bar wM^{\rm cap}$ for every $v\in A$ in
the original weights.  Since
$1/\min\{q,p_{\rm cap}\}\le1/q+1/p_{\rm cap}$, the load $\Phi_L$ of
\eqref{tree:eq:PhiL} increases by at most
$2\len(T_L)/p_{\rm cap}\le2\len(S)/p_{\rm cap}$, so the bound $D$ of
\eqref{tree:eq:D} increases by at most $4\len(S)/p_{\rm cap}$, and
Lemma~\ref{tree:lem:structural} gives
\begin{equation}
M^{\rm cap}\le2\Phi+2R+4\len(S)/p_{\rm cap}.
\label{lin:eq:cap}
\end{equation}

\textbf{The algorithm.} Let $\varepsilon\in(0,1]$ be rational.  If $n\le k$, park one robot at
each site.  Otherwise, let $C_{\rm lo}:=w_{\min}d_{\min}$ and
$C_{\rm hi}:=2w_{\max}\len(T)$; then $C_{\rm lo}\le\OPT_k$ by
Section~\ref{sec:prelim}, and $C_{\rm hi}$ is accepted, since its
first depot has weight $w_{\max}$, so $\frac32P_1=3\len(T)$, at least
the diameter of $T$.  Run bisection on
$[\mathrm{Lo},\mathrm{Up}]:=[C_{\rm lo},C_{\rm hi}]$, maintaining the
invariants that $\mathrm{Up}$ is accepted and $\mathrm{Lo}\le\OPT_k$:
for the midpoint $C_{\rm mid}$, set $\mathrm{Up}:=C_{\rm mid}$ if the
procedure accepts $C_{\rm mid}$, and $\mathrm{Lo}:=C_{\rm mid}$
otherwise, in which case $C_{\rm mid}\le\OPT_k$ by
Lemma~\ref{lin:lem:accept}.  Acceptance need not be monotone in
$C$; the bisection uses only the two invariants, and stops once
$\mathrm{Up}\le(1+\xi)\mathrm{Lo}$, where
$\xi:=\varepsilon/(2(16k-13))$.  Let $C:=\mathrm{Up}$, and give robot
$i$ the cluster $A_i$ produced at $C$ (a cluster consisting of its
depot alone is served by parking its robot there); the remaining
robots idle.  Every other cluster $A_i$ runs the capped frame schedule
on $S_i=T[A_i]$ in the original tree, with $p_{\rm cap}$ the least
power of two satisfying
$p_{\rm cap}\ge\max\{2,\ 16(n-1)(k+\frac12)/\varepsilon\}$.

\begin{proof}[Proof of Theorem~\ref{tree:thm:main}(ii)]
At termination $C\le(1+\xi)\OPT_k\le2\OPT_k$.  Fix a cluster $A_i$ with
at least two sites.  Since $i\le k$, Lemma~\ref{lin:lem:restore} gives
$\bar w_iR_i\le(k+\frac12)C$, so by Lemma~\ref{lin:lem:slab},
$2\bar w_i\Phi_i+2\bar w_iR_i\le(16k-13)C+(12k+1)\OPT_k$.  As
$\len(S_i)\le(n-1)R_i$, the last term of \eqref{lin:eq:cap} is bounded by
\[
\frac{4\bar w_i\len(S_i)}{p_{\rm cap}}
\le\frac{4(n-1)(k+\frac12)C}{p_{\rm cap}}
\le\frac{8(n-1)(k+\frac12)}{p_{\rm cap}}\OPT_k
\le\frac\varepsilon2\OPT_k.
\]
Hence every $v\in A_i$ satisfies
\[
w_vL_v\le\bar w_iM^{\rm cap}_i
\le\bigl((16k-13)(1+\xi)+12k+1+\tfrac\varepsilon2\bigr)\OPT_k
=(28k-12+\varepsilon)\OPT_k.
\]

\textbf{Explicit output.} All turnover times divide $p_{\rm cap}$, so each robot repeats its first
$p_{\rm cap}$ frames.  Each frame consists of the fixed tour $Q$, the tour
$P_t$, and a wait at the depot.  With $V_T$ the vertex set of the
subdivided input tree, the output lists $O(k|V_T|p_{\rm cap})
=O(k^2n|V_T|/\varepsilon)$ tour vertices.  Different robots may have
different frame lengths.

\textbf{Running time.} The number of bisection trials is
$O(\log(C_{\rm hi}/(\xi C_{\rm lo})))$.
Since $C_{\rm hi}/C_{\rm lo}=2\rho\len(T)/d_{\min}$, this is polynomial in
the input bit length and $\log(k/\varepsilon)$.  A trial performs at most
$k$ contractions.  Each computes distances from $a_i$, subdivides the
edges that cross the boundary of the ball, and merges the vertices of the
ball.  This takes polynomially many arithmetic operations and does not
increase the number of vertices.  Every edge of a contracted tree is a
sub-segment of an original edge, so its length is at most $\len(T)$.  All
these lengths are integer combinations of the original edge lengths and
the radii $P_l/2$, so they have a common denominator of polynomial bit
length; each $P_l=C/\bar w_l$ has polynomial bit length because every
bisection step adds one bit to the denominator.  Finally, all periods are
at most $p_{\rm cap}$, which is polynomial in $n$, $k$ and
$1/\varepsilon$, so Lemma~\ref{tree:lem:dyadic} and the frame
construction run in polynomial time.
\end{proof}

\section{NP-hardness on trees}
\label{sec:hardness}
The hardness proof reduces from Dense Pinwheel Scheduling. An instance is
a list of positive integers $A=(a_1,\ldots,a_m)$ satisfying $\sum_{i=1}^m1/a_i=1$.
Different positions of the list are distinct tasks, even when their periods
are equal. We use the two-sided formulation: a Pinwheel schedule is a
bi-infinite sequence $(y_t)_{t\in\mathbb Z}$ of tasks such that task $i$
occurs at least once in every $a_i$ consecutive integer slots.
Kleinberg and Mishra~\cite[Corollary~5.1]{kleinberg2026} prove
NP-completeness with exponentially large periods. Kobayashi, Lin, and
Swernofsky~\cite[Theorem~1.1]{kobayashi2026} prove strong
NP-completeness, under the name Dense Pinwheel Packing, with a
feasibility notion that coincides with ours.

\subsection{One robot on a star}

From instance $A$, form a star with center $c$ and task leaves
$s_1,\ldots,s_m$.  Every edge has length $1/2$.  Give the center weight $1$ and leaf $s_i$ weight
$1/a_i$.  We ask whether one robot can achieve weighted latency at most $1$.

\begin{lemma}\label{lem:star-pinwheel}
The star has a one-robot schedule of cost at most $1$ if and only if $A$
is schedulable.
\end{lemma}

\begin{proof}
Suppose first that $A$ has a Pinwheel schedule.  Restrict it to the
nonnegative slots.  During each integer slot $t=0,1,2,\ldots$, if task $i$
is scheduled, the robot leaves $c$ at time $t$, reaches $s_i$ at $t+1/2$,
and returns to $c$ at $t+1$.  The center is visited at every integer
time.  Since every block of $a_i$ Pinwheel slots contains task $i$, the first
visit to $s_i$ occurs by time $a_i-1/2$, and consecutive visits are at most
$a_i$ time units apart.  Hence $L_{s_i}\le a_i$ and
$(1/a_i)L_{s_i}\le1$.

Conversely, consider a star schedule of cost at most $1$.  We may assume
the robot is at $c$ at time $0$: restarting at its first visit to $c$,
then replacing every task-free excursion by waiting at $c$, cannot
increase any latency.  Consider a remaining maximal interval $[u,v]$
away from $c$ that visits a task; it is bracketed by visits to $c$, so
$v-u\ge1$ (reaching a leaf and returning costs at least one unit) while
$v-u\le1$ (the center has weight $1$ and the schedule has cost at most
$1$).  Hence
\[
        v-u=1.
\]
Visiting two different leaves and returning to $c$ would take length
$2$, so each such excursion serves exactly one task, with its visit at
time $u+\tfrac12$.

Number the excursions $j=1,2,\ldots$ in chronological order, and let $y_j$
be the task served by excursion $j$.  Because each excursion has duration
$1$ and waiting time at $c$ is nonnegative, the visit to task $y_j$ occurs
at time at least $j-1/2$.  For any task $i$, its first visit occurs at time
at most $a_i$, so its first excursion index satisfies $j\le a_i$ because
$j,a_i\in\mathbb Z$.  Likewise, if excursions $j<j'$ give consecutive
visits to task $i$, the elapsed time between their midpoints is at least
$j'-j$, and hence $j'-j\le a_i$.  Therefore every block of $a_i$
consecutive slots contains task $i$, so $y_1,y_2,\ldots$ is a valid
one-sided Pinwheel schedule.

After every task has appeared, record for each task the number of slots since
its last occurrence.  Each coordinate lies in $\{0,\ldots,a_i-1\}$, so
the state space is finite.  Along the infinite feasible sequence some state
repeats, producing a feasible directed cycle.  Repeating this cycle in both
directions gives a two-sided periodic Pinwheel schedule.  Therefore $A$ is
schedulable.
\end{proof}

\subsection{Forcing one robot per copy}

The star encodes one Pinwheel schedule. To use the same construction for several robots, we must rule out cooperation between copies.

Fix $k\ge2$, take $k$ identical copies of the star above with centers
$c_1,\ldots,c_k$, and connect the centers in a path using edges of
length $3$; the result is a tree in which all weights are unchanged
and the target weighted latency remains $1$.

\begin{proof}[Proof of Theorem~\ref{thm:hardness}]
For $k=1$, Lemma~\ref{lem:star-pinwheel} and the NP-hardness of Dense Pinwheel
Scheduling give the result.

Now fix $k\ge2$.  If $A$ is schedulable, assign one robot to each star copy and
run the one-robot schedule from Lemma~\ref{lem:star-pinwheel} independently in
each copy.

For the reverse direction, suppose the connected tree has a $k$-robot
schedule of cost at most $1$.  Every center has weight $1$, so every time interval of
length $3/2$ contains a visit to each of the $k$ centers.  Two different
centers are at distance at least $3$, hence a single robot can visit at most
one center during such an interval.  Therefore every one of the $k$ robots
must visit exactly one center in every $3/2$-interval.

A robot cannot travel between distinct centers: a center-to-center trip has
length at least $3$, so it contains a $3/2$-interval in which that robot sees
no center, a contradiction.  Thus no robot ever visits two distinct centers.
Since all $k$ centers must be visited and there are exactly $k$ robots, each
robot is associated with a unique center and each center with a unique robot.
Moreover, every $3/2$-interval contains a visit by that robot to its
associated center.

We can then truncate each assigned robot at its first visit to its center and
replace excursions into connecting edges by waiting at the center, without
increasing any latency.  The restriction to each star is therefore a feasible
one-robot star schedule; by Lemma~\ref{lem:star-pinwheel}, $A$ is
schedulable.

For fixed $k$, the construction increases the input size by only a constant
factor, so the reduction is polynomial. The only edge lengths and weights are $1/2$, $3$, $1$ and $1/a_i$. Since the strongly NP-hard family of~\cite{kobayashi2026} has polynomially bounded periods, all numerators and denominators are polynomially bounded in the number of sites.
\end{proof}

\section{A \texorpdfstring{$(4+\varepsilon)$}{(4+epsilon)}-Approximation on Paths}
\label{sec:path-overview}
Identify the path with a real interval and write the (distinct) site
coordinates as $x_1<x_2<\cdots<x_n$, with weights $w_i:=w_{x_i}$ and latencies $L_i:=L_{x_i}$. As noted in Section~\ref{sec:prelim},
the case $n\le k$ has optimum zero, so assume $n\ge k+1$.

The algorithm replaces latency bounds by power-of-two time windows,
encodes one largest window by a hierarchy of contiguous site blocks and
boundary positions, and searches these descriptions on a grid by
dynamic programming.

\subsection{Power-of-two time windows}

Round each weight upward to a power of two, $w_i'=2^{\lceil\log_2 w_i\rceil}$,
so $w_i\le w_i'<2w_i$, and let $\OPTp$ be the optimum for the rounded instance.  Write
$w'_{\max}=\max_i w_i'$ and $w'_{\min}=\min_i w_i'$.  A site is in class $h$ if $w_i'=w'_{\max}2^{-h}$.
Let $H$ be the largest class index.  Then $2^H=w'_{\max}/w'_{\min}\le2\rho$.

Fix $V>0$.  For each $h\in\{0,\ldots,H\}$ define $P_h(V):=2^hV/w'_{\max}$.
When $V$ is clear, we write simply $P_h$.  For a class-$h$ site $i$,
$P_h=V/w_i'$.  For $m\in\mathbb Z_{\ge0}$, define the \emph{aligned level-$h$ window} $W_{h,m}:=[mP_h,(m+1)P_h]$.
A schedule is \emph{$V$-window-feasible} if, for every
$h\in\{0,\ldots,H\}$ and every $m\ge0$, each class-$h$ site is visited in
$W_{h,m}$.

Because $P_{h+1}=2P_h$, every aligned level-$(h+1)$ window splits into
two aligned level-$h$ windows.

\begin{lemma}[Time-window reduction]\label{path:lem:windows}
We have $\OPTp\le2\OPT$.  Moreover:
(i) every $V$-window-feasible schedule has $\max_i w_iL_i\le2V$; and
(ii) if a schedule has $\max_i w_i'L_i\le V$, then it is
$V$-window-feasible.
\end{lemma}

\begin{proof}
Applying the rounded weights to schedules whose original cost tends to
$\OPT$ gives $\OPTp\le2\OPT$.

Fix a class-$h$ site $i$.  Its window length is $P_h=V/w_i'$.  If every
level-$h$ window contains a visit, choose one visit from each consecutive
window.  The first occurs by time $P_h$, and two consecutive chosen visits
are at most $2P_h$ apart.  Thus $L_i\le2P_h$ and
$w_iL_i\le w_i'L_i\le2V$.

Conversely, if $L_i\le P_h$, Lemma~\ref{prelim:lem:window}
implies that every level-$h$ window contains a visit.
\end{proof}

\subsection{A finite description on the path}

Consider the first level-$H$ window $W_{H,0}=[0,P_H]$, and organize the
aligned windows it contains as a complete binary tree, the
\emph{window tree}, rooted at $W_{H,0}$: a level-$h$ node is a window
$W_{h,m}\subseteq W_{H,0}$ with children $W_{h-1,2m}$ and
$W_{h-1,2m+1}$ for $h\ge1$, and the leaves are the $M=2^H$ level-$0$
windows $N_m:=W_{0,m}=[mP_0,(m+1)P_0]$ for $m=0,\ldots,M-1$.  The
window tree thus has $2^{H+1}-1=O(\rho)$ nodes, and a level-$h$ node
carries the coverage requirement for class-$h$ sites.

By a contiguous block of site indices we mean either the empty set or a set
of the form $\{p,p+1,\ldots,q\}$.  For such a block $K$ and two points
$u,v\in\mathbb R$, let $X(K)=\{x_i:i\in K\}$, $a=\min(\{u,v\}\cup X(K))$,
$b=\max(\{u,v\}\cup X(K))$, and define $g_K(u,v)=2(b-a)-|u-v|$.
For $K=\emptyset$, this gives $g_K(u,v)=|u-v|$.

\begin{lemma}[Leaf cost]\label{path:lem:band}
The minimum time needed by a unit-speed robot to start at $u$, end at $v$,
and visit every site in $K$ is $g_K(u,v)$.
\end{lemma}

\begin{proof}
	Let
	\[
	a=\min\bigl(\{u,v\}\cup X(K)\bigr),
	\qquad
	b=\max\bigl(\{u,v\}\cup X(K)\bigr).
	\]
	Any feasible path has connected image containing $u$, $v$, and $X(K)$, so
	it must reach both $a$ and $b$.  If it reaches $a$ first and then $b$, its
	length is at least
	\[
	(u-a)+(b-a)+(b-v)=2(b-a)+(u-v).
	\]
	If it reaches $b$ first and then $a$, its length is at least
	\[
	(b-u)+(b-a)+(v-a)=2(b-a)-(u-v).
	\]
	The better order has length $2(b-a)-|u-v|$.  Traversing the two extremes in
	that order and then moving to $v$ attains this value.  Waiting can be added
	if a larger time budget is available.
\end{proof}

Canonical data consist, for each robot $r$, of boundary positions
$u_r^0,\ldots,u_r^M$ and, for each leaf $N_m$, a contiguous block $K_r^m$
of site indices.  The boundary position $u_r^m$ specifies the robot's position on the real line before projection onto the input path at
time $mP_0$.  A site index in $K_r^m$ is \emph{credited} to robot $r$ in leaf $N_m$,
meaning that the canonical description requires that robot to visit the
site during $N_m$.  The data satisfy:

\textbf{(C1) Leaf feasibility.} For every $r,m$, $g_{K_r^m}(u_r^m,u_r^{m+1})\le P_0$.

\textbf{(C2) Coverage.} Every class-$h$ site lies in
$\bigcup_{r=1}^k\bigcup_{m:N_m\subseteq N}K_r^m$ for every level-$h$ node $N$.

\textbf{(C3) Node contiguity.} For every node $N$ and robot $r$,
$\bigcup_{m:N_m\subseteq N}K_r^m$ is empty or a contiguous block of indices.

\begin{lemma}[Canonical representation]\label{path:lem:canonical}
A $V$-window-feasible schedule exists if and only if canonical data
satisfying \textup{(C1)--(C3)} exist.  From such data one can construct a
continuous schedule of cost at most $2V$ for the original weights.
\end{lemma}

\begin{proof}
	Suppose first that $f_1,\ldots,f_k$ is a $V$-window-feasible schedule.
	Restrict it to the root window $W_{H,0}=[0,P_H]$.  For robot $r$ and leaf $N_m$, set
	\[
	u_r^m=f_r(mP_0),
	\qquad
	K_r^m=\{i:x_i\in f_r(N_m)\}.
	\]
	The image $f_r(N_m)$ is a compact interval, so $K_r^m$ is empty or a
	contiguous block of site indices.
	
	The restriction of $f_r$ to $N_m$ is a unit-speed path of duration $P_0$
	from $u_r^m$ to $u_r^{m+1}$ that visits every site in $K_r^m$.  By
	Lemma~\ref{path:lem:band},
	\[
	g_{K_r^m}(u_r^m,u_r^{m+1})\le P_0,
	\]
	which is (C1).
	
	Let $N$ be a level-$h$ node and let $i$ be a class-$h$ site.  Window
	feasibility gives a visit to $x_i$ at some time in $N$.  That time belongs
	to a leaf $N_m\subseteq N$, so $i\in K_r^m$ for some robot $r$.  This is
	(C2).
	
	Finally, fix $N$ and $r$.  The image $f_r(N)$ is an interval and
	\[
	f_r(N)=\bigcup_{m:N_m\subseteq N}f_r(N_m).
	\]
	Hence the site indices whose coordinates lie in $f_r(N)$ form a contiguous
	block.  By the definition of the leaf blocks, that set is
	\[
	\bigcup_{m:N_m\subseteq N}K_r^m,
	\]
	which proves (C3).
	
	Conversely, suppose canonical data satisfying (C1)--(C3) are given.  For
	each robot and leaf, Lemma~\ref{path:lem:band} and (C1) give a unit-speed
	path from $u_r^m$ to $u_r^{m+1}$ that visits every site in $K_r^m$ within
	time $P_0$.  Insert waiting if the minimum required time is smaller than
	$P_0$.  Adjacent leaf paths have the same boundary position, so they
	concatenate to a continuous 1-Lipschitz map
	\[
	\varphi_r:[0,P_H]\to\mathbb R.
	\]

    Although these trajectories were constructed on the real line, the robots
    must remain on the finite input path. Identify the subpath spanning all
    sites with $[x_1,x_n]$ and let
    \[
    \operatorname{clip}(z)=\min\{x_n,\max\{x_1,z\}\}
    \]
    be the nearest-point projection onto this interval.
    
    Replace each $\varphi_r$ by $\operatorname{clip}\circ\varphi_r$. Since $\operatorname{clip}$ is 1-Lipschitz,
    the projected trajectories remain 1-Lipschitz. Moreover,
    $\operatorname{clip}(x_i)=x_i$ for every site, so every credited site visit is
    preserved. Projecting the concatenated trajectory also preserves
    continuity at all shared leaf boundaries. Hence the projected
    trajectories satisfy every coverage requirement and lie entirely
    inside the input path.
    
    In what follows, write $\varphi_r$ for these projected trajectories.
    
	Extend $\varphi_r$ by reflection.  With period $2P_H$, define
	\[
	f_r(t)=
	\begin{cases}
		\varphi_r(\tilde t),&0\le\tilde t\le P_H,\\[1mm]
		\varphi_r(2P_H-\tilde t),&P_H\le\tilde t<2P_H,
	\end{cases}
	\]
	where $\tilde t$ is $t$ modulo $2P_H$.  The resulting trajectory is
	continuous and 1-Lipschitz.
	
	By (C2), every class-$h$ site is visited in every level-$h$ node contained
	in $W_{H,0}$.  Reflection about $P_H$ maps each aligned level-$h$ window in
	$[P_H,2P_H]$ onto an aligned level-$h$ window in $W_{H,0}$, because
	$P_H/P_h=2^{H-h}$ is an integer.  Translation by $2P_H$ also maps aligned
	level-$h$ windows to aligned level-$h$ windows.  Thus the infinite schedule
	is $V$-window-feasible.  By
	Lemma~\ref{path:lem:windows}, its cost for the original weights is at most
	$2V$.
\end{proof}

Let $V^*:=\inf\{V>0:\text{ canonical data exist at parameter }V\}$.
Canonical feasibility is monotone in $V$: the blocks and boundary positions
remain feasible when the leaf budget $P_0$ is increased.  By
Lemmas~\ref{path:lem:windows} and~\ref{path:lem:canonical},
\begin{equation}
        V^*\le\OPTp\le2\OPT.
\label{path:eq:vstar}
\end{equation}

\subsection{Discretizing boundary positions}
The blocks have finitely many choices, but the boundary positions are real numbers. A single credited site suffices to localize all the boundary positions of a robot.

\begin{lemma}[Boundary locality]\label{path:lem:locality}
    Suppose canonical data are feasible at parameter $V$. If robot $r$ credits
    at least one site, choose one such site $x_{i(r)}$. Then every boundary
    position of that robot satisfies
    \[
    |u_r^m-x_{i(r)}|\le P_H(V).
    \]
    If a robot credits no site, all its blocks may be left empty and all its
    boundary positions may be replaced by $x_1$.
\end{lemma}

\begin{proof}
    A robot with no credited site is irrelevant to (C2) and (C3), and the
    constant trajectory at $x_1$ satisfies (C1).

    For a robot that credits a site, consider the real-line realization
    of the canonical data on the root window, before the final projection
    onto the input path, as in the proof of
    Lemma~\ref{path:lem:canonical}.
    Both $x_{i(r)}$ and every $u_r^m$ lie in the image of this
    1-Lipschitz trajectory during an interval of duration $P_H(V)$.
    The diameter of that image is at most $P_H(V)$, which proves
    the claim.
\end{proof}

Fix $\eta\in(0,1]$ and, for a parameter $V$, set $\delta(V)=\eta P_0(V)/2$.
We use the site-anchored grid $\Gamma(V)=\{x_i+j\delta(V):1\le i\le n,\
j\in\mathbb Z,\ |j|\delta(V)\le P_H(V)+\delta(V)\}$.
Each anchor allows $O(P_H/\delta+1)$ offsets. Since $P_H/P_0=2^H=O(\rho)$, independently of $V$,
\begin{equation}
        G:=|\Gamma(V)|=O\!\left(\frac{n\rho}{\eta}\right).
\label{path:eq:grid-size}
\end{equation}

To round a shared boundary position we must control the cost on both adjacent leaves.

\begin{lemma}[Endpoint stability]\label{path:lem:endpoint}
    For every fixed block $K$,
    \[
    |g_K(u,v)-g_K(u',v')|
    \le |u-u'|+|v-v'|.
    \]
\end{lemma}

\begin{proof}
    Take an optimal path from $u'$ to $v$ visiting $K$ and prepend the segment
    from $u$ to $u'$. This shows
    \[
    g_K(u,v)\le g_K(u',v)+|u-u'|.
    \]
    Interchanging $u$ and $u'$ gives the reverse inequality. The same argument
    at the final endpoint gives
    \[
    |g_K(u,v)-g_K(u,v')|\le|v-v'|.
    \]
    The triangle inequality proves the stated bound.
\end{proof}

Let $Q(V)$ be the predicate that canonical data exist at parameter $V$
with all boundary positions in $\Gamma(V)$.

\begin{lemma}[Rounding]\label{path:lem:round}
If canonical data exist at $V$, then $Q((1+\eta)V)$ holds.
\end{lemma}
\begin{proof}
Suppose canonical data exist at parameter
    $V$, and put
    \[
    V^+=(1+\eta)V,
    \qquad
    P_0^+=(1+\eta)P_0(V),
    \qquad
    \delta^+=\delta(V^+)=\frac{\eta P_0^+}{2}.
    \]
    If a robot credits no site, replace it by the constant position $x_1$,
    which belongs to $\Gamma(V^+)$. Otherwise choose one credited site
    $x_{i(r)}$.
    By Lemma~\ref{path:lem:locality}, each old boundary position $u_r^m$
    is within $P_H(V)\le P_H(V^+)$ of this anchor. Choose the nearest integer
    multiple of $\delta^+$ from the anchor. The displacement is at most
    $\delta^+/2$, and the chosen point satisfies the offset bound in the
    definition of $\Gamma(V^+)$. Round each shared boundary only once.

    The blocks are unchanged. On one leaf, both endpoints move by at most
    $\delta^+/2$, so Lemma~\ref{path:lem:endpoint} increases its cost by at
    most $\delta^+$. Since $\eta\le1$,
    \[
    \delta^+
    =\frac{\eta(1+\eta)P_0(V)}{2}
    \le\eta P_0(V).
    \]
    Therefore the rounded leaf cost is at most
    \[
    P_0(V)+\delta^+
    \le(1+\eta)P_0(V)
    =P_0^+.
    \]
    Conditions (C2) and (C3) are unchanged, so the rounded data are canonical
    at parameter $V^+$ and all boundary positions lie in $\Gamma(V^+)$.
    Hence $Q((1+\eta)V)$ holds.
\end{proof}

\subsection{Dynamic programming on the window tree}
By (C3), one block per robot suffices to record all credits within a node. At a node $N$, a state
    contains, for each robot $r$, a block $\kappa_r(N)$ and two grid points
    $e_r(N),s_r(N)$. The intended meaning is that $\kappa_r(N)$ is the union
    of all leaf blocks credited to robot $r$ inside $N$, while $e_r(N)$ and
    $s_r(N)$ are its positions at the left and right endpoints of $N$.

    At a leaf, the state is feasible exactly when
    \[
    g_{\kappa_r}(e_r,s_r)\le P_0(V)
    \]
    for every robot and the class-$0$ sites are covered by the $k$ blocks.
    For a level-$h$ internal node $N$ with children $N_1,N_2$, two feasible
    child states can be joined when, for each robot, the exit point from $N_1$
    equals the entry point to $N_2$ and the union of the two child blocks is
    contiguous. The parent block is this union, its entry and exit points are
    inherited from the outer child endpoints, and all class-$h$ sites must be
    covered by the parent blocks. A root state is accepting with no further
    restriction on its two outer endpoints.

\begin{proposition}[Grid approximation]\label{path:prop:grid}
For fixed $k$, the predicate $Q(V)$ can be decided in
$O(\rho\,n^{4k}G^{3k})$ arithmetic operations, where $G$ is given by \eqref{path:eq:grid-size}.
It has the following two properties.
(i) If $Q(V)$ holds, a schedule of cost at most $2V$ can be
constructed; and (ii) if canonical data exist at parameter $V$, then
$Q((1+\eta)V)$ holds.
\end{proposition}

\begin{proof}
An induction on the window tree shows that the feasible states at each node
    are exactly the summaries of grid-restricted canonical data on that node.
    Therefore the dynamic program decides $Q(V)$.

Tracing back an accepting root state gives canonical data. Lemma~\ref{path:lem:canonical} realizes them on the finite input path by clipping and reflection, even if some grid points lie outside the path. This proves (i), and Lemma~\ref{path:lem:round} gives (ii).

For the running time, a contiguous block has $O(n^2)$ possibilities. A
    transition at one internal node is determined by the two child blocks for
    each robot, giving $O(n^{4k})$ choices, and by the left, middle, and right
    grid positions for each robot, giving $O(G^{3k})$ choices. The parent state
    is then fixed. The window tree has $O(2^H)=O(\rho)$ nodes, so one evaluation
    of $Q(V)$ uses
    \[
    O\!\left(\rho\,n^{4k}G^{3k}\right)
    \]
    arithmetic operations. The work at leaves is no larger than this bound.

    The projection does not affect this complexity bound. Each minimum-time
    leaf trajectory has a constant number of linear pieces, and projecting
    a linear piece onto $[x_1,x_n]$ introduces at most a constant number
    of additional pieces.
\end{proof}

The grid depends on $V$, so $Q(V)$ need not be monotone; we never use
monotonicity of $Q$.

\subsection{Search and approximation ratio}

Let $D=x_n-x_1$, let $d_{\min}$ be as in Section~\ref{sec:prelim}, and
define $A=w_{\min}d_{\min}$ and $B=2w_{\max}D$.

\begin{lemma}[Bracketing]\label{path:lem:bracketing}
For $n\ge k+1$, $A\le\OPT\le B$.
\end{lemma}

\begin{proof}
	For the upper bound, let one robot patrol the interval $[x_1,x_n]$ back and
	forth.  Its period is $2D$, so every site has latency at most $2D$.  Hence
	\[
	\OPT\le2w_{\max}D=B.
	\]
	
	The lower bound $\OPT\ge w_{\min}d_{\min}=A$ is shown in
	Section~\ref{sec:prelim}.
\end{proof}

Set $\eta=\varepsilon/16$.  If $Q(A)$ holds,
Proposition~\ref{path:prop:grid}(i) gives a schedule of cost at most
$2A\le2\OPT$.  Otherwise let $\mathrm{Lo}=A$ and
$\mathrm{Up}=2B(1+\eta)^2$, so $\neg Q(\mathrm{Lo})$; since
$V^*\le2B$ by \eqref{path:eq:vstar} and canonical feasibility is
monotone, canonical data exist at $2B(1+\eta)$, and
Proposition~\ref{path:prop:grid}(ii) gives $Q(\mathrm{Up})$.  Bisect
arithmetically, replacing $\mathrm{Up}$ or $\mathrm{Lo}$ by the midpoint
according to whether $Q$ holds there, so that $\neg Q(\mathrm{Lo})$ and
$Q(\mathrm{Up})$ are maintained, and stop when
$\mathrm{Up}-\mathrm{Lo}\le\eta\,\mathrm{Lo}$.  Since $Q(\mathrm{Lo})$ is
false, Proposition~\ref{path:prop:grid}(ii) shows that canonical data do
not exist at $\mathrm{Lo}/(1+\eta)$, so $\mathrm{Lo}\le(1+\eta)V^*$, and
the stopping rule gives
\begin{equation}
        \mathrm{Up}
        \le(1+\eta)\mathrm{Lo}
        \le(1+\eta)^2V^*.
\label{path:eq:up-bound}
\end{equation}

Trace back an accepting state for $Q(\mathrm{Up})$ and realize its canonical
data.  By Proposition~\ref{path:prop:grid}, \eqref{path:eq:up-bound}, and
\eqref{path:eq:vstar}, the resulting schedule satisfies
$\max_i w_iL_i\le2\,\mathrm{Up}\le2(1+\eta)^2V^*\le4(1+\eta)^2\OPT$.
For $\eta=\varepsilon/16$ and $0<\varepsilon\le1$,
$4(1+\eta)^2=4+\varepsilon/2+\varepsilon^2/64\le4+\varepsilon$.
This proves the approximation guarantee in Theorem~\ref{path:thm:main}.

\textbf{Running time and output.} The window tree has $O(\rho)$ nodes,
and \eqref{path:eq:grid-size} with $\eta=\varepsilon/16$ gives
$G=O(n\rho/\varepsilon)$.  Hence one evaluation of $Q$ takes
\[
O\!\left(
        n^{7k}\rho^{3k+1}\varepsilon^{-3k}
\right)
\]
arithmetic operations.

The bisection interval initially has length $O(B)$ and the search stops no later than when
its length is at most $\eta A$.  Hence the number of evaluations of $Q$ is
\[
O\!\left(\log\frac{B}{\eta A}\right).
\]
Since
\[
\frac{B}{A}
=2\rho\frac{D}{d_{\min}},
\]
the logarithm of $B/A$ is polynomially bounded by the input bit length.
The dependence on the accuracy parameter contributes only
$O(\log(1/\varepsilon))$ bisection steps.

All numbers manipulated by the algorithm are rational.  Bisection
midpoints add at most one denominator bit per iteration.  A grid point has
the form
\[
x_i+j\delta(V),
\qquad
|j|=O\!\left(\frac{\rho}{\eta}\right),
\]
so its bit length is polynomial in the input bit length,
$\log(1/\varepsilon)$, and the number of bisection steps.  The comparisons
in the dynamic program therefore take polynomial bit complexity.

Finally, traceback gives one block per robot per leaf, together with the
shared boundary positions.  Lemma~\ref{path:lem:band} realizes each leaf
by a path with a constant number of linear pieces.  There are $2^H=O(\rho)$ leaves.  The output can
therefore be stored as $O(k\rho)$ linear pieces on $W_{H,0}$, together
with the reflection and period rules from
Lemma~\ref{path:lem:canonical}.

\section{AI Statement}
\label{sec:ai}
We used AI tools, including large language models such as Anthropic's Opus and Fable, and OpenAI's Sol and Astra, throughout this work to identify relevant literature, develop research ideas, explore algorithmic approaches, and test mathematical arguments. In several cases, we supplied initial ideas and used AI tools to develop them into formal proofs, including intermediate lemmas and theorems. AI tools contributed to all three main technical directions: approximation algorithms on trees, approximation algorithms on paths, and the hardness result.

The authors critically examined and refined AI-generated arguments. We resolved mathematical issues through further analysis and, in some cases, additional AI-assisted verification. The authors reviewed and verified the final results and take full responsibility for the paper's mathematical correctness and integrity.

\bibliography{references}

\end{document}